\documentclass[preprint,12pt,authoryear]{elsarticle}

\usepackage{amssymb}
\usepackage{amsmath}
\usepackage{graphicx}
\usepackage{booktabs}
\usepackage{array}
\usepackage{lineno}
\usepackage{tabularx}
\usepackage{xcolor}
\usepackage{xurl}
\usepackage[hidelinks]{hyperref}

\journal{Epidemics}

\begin{document}

\begin{frontmatter}

\title{Precision-Based Sample Size Determination for Epidemiological Simulations}

\author[isp]{Benjamin Panny\corref{cor1}}
\ead{bmp83@pitt.edu}

\author[isp,ie]{M. Amin Rahimian}
% \ead{rahimian@pitt.edu}

\author[hpm]{Praveen Kumar}
% \ead{prk52@pitt.edu}

\author[isp,dbmi]{Harry Hochheiser}
% \ead{harryh@pitt.edu}

\cortext[cor1]{Corresponding author}

\affiliation[isp]{
    organization={Intelligent Systems Program, School of Computing and Information, University of Pittsburgh},
    city={Pittsburgh},
    % postcode={15260},
    state={Pennsylvania},
    country={USA}
}

\affiliation[ie]{
    organization={Department of Industrial Engineering, Swanson School of Engineering, University of Pittsburgh},
    city={Pittsburgh},
    % postcode={15261},
    state={Pennsylvania},
    country={USA}
}

\affiliation[hpm]{
    organization={Department of Health Policy and Management, School of Public Health, University of Pittsburgh},
    city={Pittsburgh},
    % postcode={15261},
    state={Pennsylvania},
    country={USA}
}

\affiliation[dbmi]{
    organization={Department of Biomedical Informatics, School of Medicine, University of Pittsburgh},
    city={Pittsburgh},
    state={Pennsylvania},
    country={USA}
}

\begin{abstract}
Epidemiological simulation models require samples of outcome trajectories to characterize their behavior. However, modelers often choose trajectory counts heuristically without explicitly considering the precision required to estimate downstream quantities and distributions. We investigate two complementary approaches to precision-based sample size determination: adaptive stopping based on the sampling variability of downstream statistics and a priori sample size determination using distribution--free error bounds. We evaluated adaptive sample size determination for predictive quantiles using 11 models submitted to the influenza scenario modeling hub across three vaccination scenarios. Bootstrap quantile standard errors varied substantially across models, scenarios, horizons, and quantiles. Local quantile sparsity, quantile level, and trajectory count explained 91\% of this variation, reflecting how local sparsity translates probability-scale uncertainty into outcome-scale quantile uncertainty. Adaptive stopping achieved median trajectory savings of 72.2\% at an evaluated uncertainty tolerance of 7,500 (2.194 per 100,000) weekly incident hospitalizations across all horizons and monitored quantiles through 0.95. Ensembles constructed from stopped submissions generally agreed closely with full-submission ensembles. In a complementary simulation study, we used distribution--free CDF bounds to determine a priori sample sizes for precise estimation of multiple public health outcome distributions. Together, these approaches allow modelers to determine simulation sample sizes adaptively or a priori based on downstream precision requirements and intended reuse.
\end{abstract}


\end{frontmatter}

%% \linenumbers

\section{Introduction}
\label{sec:introduction}
Simulation is central to modern epidemiological modeling. Individual-based, agent-based, network, microsimulation, and other stochastic models generate samples of epidemic trajectories for different scientific purposes. A recent systematic review of 855 individual-based respiratory-pathogen studies categorized reported study aims as intervention impact assessment (43.6\%), understanding epidemic spread (31.6\%), theoretical advancement (10.9\%), behavioral influence on spread (6.2\%), other aims (4.2\%), and forecasting (3.5\%) \citep{mhadeMappingLandscapeIndividualbased2026}. These different study aims imply diverse requirements for the precision of estimated quantities from simulation outputs, leading to a natural question: how many simulated trajectories are needed for the intended downstream use?

Answering this question requires quantifying how precisely a sample of trajectories estimates features of a model--output distribution. This sampling uncertainty differs from data uncertainty, parameter uncertainty, structural uncertainty, process uncertainty, and scenario uncertainty, which shape the underlying distribution \citep{dagostinomcgowanQuantifyingUncertaintyMechanistic2021,briggsModelParameterEstimation2012a}. Quantifying sampling uncertainty also differs from sensitivity analysis, which examines how variation in model inputs affects model outputs \citep{luGlobalSensitivityAnalysis2023}. 

Modelers can determine sample sizes according to the precision requirements of their downstream analyses, either adaptively from estimated sampling variability or a priori from theoretical guarantees \citep{chenQuantileToleranceintervalEstimation2006,hoadAutomatedSelectionNumber2010, morrisUsingSimulationStudies2019}. For a specified statistic, such as cumulative burden, peak timing, an exceedance probability, or a predictive quantile, modelers can assess the statistic's sampling uncertainty. For broader distributional fidelity, simultaneous cumulative distribution function (CDF) confidence bands \citep{dvoretzkyAsymptoticMinimaxCharacter1956,massartTightConstantDvoretzkyKieferWolfowitz1990} provide uniform probability-error guarantees across outcomes and forecast horizons. For simulations supporting specific decisions, expected loss or value of information can also guide simulation effort \citep{jacksonValueInformationAnalysis2022,sheaAdaptiveManagementValue2014,rungeScenarioDesignInfectious2024}.

Collaborative modeling hubs provide a useful setting for studying this sampling problem for epidemiological simulations because their downstream quantities are explicitly defined \citep{reichCollaborativeHubsMaking2022}. Participating modelers generate trajectories under common epidemiological scenarios for comparison and aggregation across models \citep{reichCollaborativeHubsMaking2022,cramerUnitedStatesCOVID192022,borcheringPublicHealthImpact2023}. Scenario modeling hubs (SMHs) commonly summarize these trajectories through predictive quantiles, CDFs, and multi-model ensembles, while retaining complete trajectories supports additional downstream analyses \citep{howertonContextdependentRepresentationBetweenmodel2023,looUSCOVID19Influenza2024,sherrattCharacterisingInformationGains2024}.

% \subsection{Study objectives and contributions}
In this study, we characterize differences in quantile estimation uncertainty across multiple influenza models, perform adaptive stopping based on quantile standard-error monitoring, and assess the resulting effects on multi-model ensembles. In a complementary simulation experiment, we demonstrate a priori sample size determination for precisely estimating distributions of public health outcomes such as cumulative hospitalizations, peak epidemic timing, and peak epidemic magnitude.

\section{Methods}
\label{sec:methods}

\begin{figure}[p]
\centering
\includegraphics[width=\textwidth]{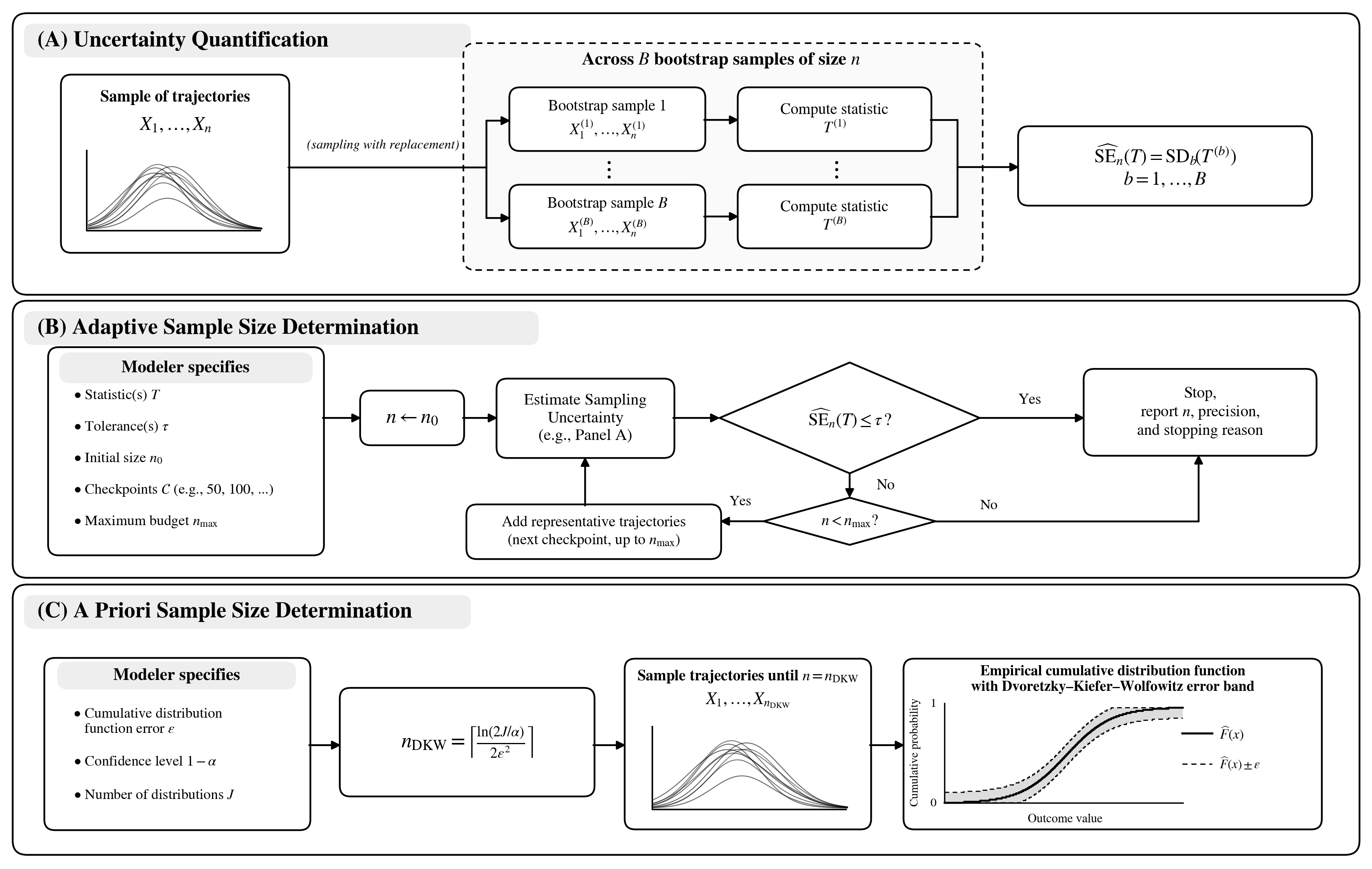}
\caption{Workflow for uncertainty quantification and sample size determination. (A) Nonparametric bootstrap estimation of the standard error of a statistic $T$ using $B$ bootstrap samples. (B) Adaptive sample size determination by evaluating estimated standard error against a specified tolerance at successive checkpoints until the tolerance is met or the maximum trajectory budget is reached. (C) A priori sample size determination using the Dvoretzky--Kiefer--Wolfowitz (DKW) inequality to determine the number of trajectories required for a specified cumulative distribution function (CDF) error tolerance, confidence level, and number of distributions.}
\label{fig:methodology_workflow}
\end{figure}

We examine one approach to uncertainty quantification and two complementary approaches to precision-based sample size determination, as summarized in Figure~\ref{fig:methodology_workflow}.

\subsection{Influenza scenario modeling hub data}
\label{sec:smh_data}

SMHs coordinate projections from multiple epidemiological models under common scenarios and projection targets, enabling comparison and aggregation across models \citep{rungeScenarioDesignInfectious2024,looUSCOVID19Influenza2024}. We analyzed the 2025-07-29 influenza SMH round \citep{midasnetworkFluScenarioModeling2026}, which examined three vaccination scenarios. Scenario A assumed business-as-usual vaccine coverage matching the 2023--24 influenza season. Scenario B assumed 35\% lower vaccine coverage among people younger than 65 years. Scenario C assumed no influenza vaccination in any age group. For each scenario, our analysis included 11 influenza models that submitted trajectories projecting U.S. national, all-age incident hospitalizations for 43 weekly horizons.

The contributing models included deterministic and stochastic compartmental models, metapopulation and individual-based simulations, statistical time-series models, and hybrid approaches (see \nameref{sec:code_data}). Their submitted trajectories reflected different combinations of parameter and calibration uncertainty, process stochasticity, initial-condition variation, and spatial aggregation. The SMH documentation specified 300--600 trajectories per submission and required paired simulation parameters across vaccination scenarios \citep{midasnetworkFluScenarioModeling2026}. Although the documentation required pairing across scenarios, we analyzed each model--scenario combination independently. We used each combination's available number of submitted trajectories, denoted $N_{ms}$ for model $m$ and scenario $s$.

\subsection{Quantifying quantile uncertainty in SMH models}
\label{sec:quantile_uncertainty}

We estimated the sampling uncertainty of predictive quantiles using a nonparametric trajectory bootstrap (Figure~\ref{fig:methodology_workflow}A; \citealp{efronBootstrapMethodsAnother1979}). For each model--scenario combination, we sampled $N_{ms}$ trajectories with replacement from the submitted set in each of 20,000 bootstrap samples. In each bootstrap sample, we computed empirical quantiles at all 43 horizons on a grid of 99 interior centiles, the 0.025 and 0.975 quantiles, and the minimum and maximum. We calculated the quantile standard error of each estimated quantile as the standard deviation of its estimates across bootstrap samples. 

We then examined how quantile sampling uncertainty depended on the local structure of the predictive distribution. Under independent sampling and standard regularity conditions, classical quantile sampling theory gives the approximate standard error of an empirical quantile as \citep[Sec.~2.3.3]{serflingApproximationTheoremsMathematical1980}

\begin{equation}
\operatorname{SE}\{\widehat Q_n(q)\}
\approx
s(q)\sqrt{\frac{q(1-q)}{n}},
\qquad s(q)=\frac{1}{f\{Q(q)\}},
\label{eq:theory_proxy}
\end{equation}

where $Q(q)$ is the population quantile function, $f\{Q(q)\}$ is its density at that quantile, and $s(q)$ is quantile sparsity \citep{tukeyWHICHPARTSAMPLE1965}. The factor $\sqrt{q(1-q)/n}$ describes sampling uncertainty on the probability scale, while sparsity converts that uncertainty to the outcome scale. Quantiles in regions of lower predictive density thus have greater sampling uncertainty for a given trajectory count, while zero-density gaps can produce nonvanishing quantile standard errors even as the trajectory count increases. We used linear regression to evaluate how well this relationship explained observed quantile standard errors across 23 quantile levels (\(q=0.01\), \(0.025\), \(0.05, 0.10, \ldots, 0.95\), \(0.975\), and \(0.99\)), 43 horizons, and all model--scenario combinations. The Supplementary Material provides additional details on uncertainty estimation, sparsity estimation, nonvanishing quantile standard errors, and regression model comparisons.

\subsection{Adaptive sample size determination based on statistical precision}
\label{sec:adaptive_stopping}

Adaptive sample size determination monitors the sampling uncertainty of downstream statistics as simulated trajectories accumulate (Figure~\ref{fig:methodology_workflow}B; \citealp{hoadAutomatedSelectionNumber2010}). Let $T$ denote a statistic estimated from $n$ trajectories and $\widehat U_n(T)$ its estimated sampling uncertainty. Simulation can stop when

\begin{equation}
\widehat U_n(T) \leq \tau,
\label{eq:generic_precision}
\end{equation}

where $\tau$ is an uncertainty tolerance threshold. The statistic, uncertainty estimator, and tolerance depend on the intended downstream analysis. When multiple statistics require a common precision criterion, the rule can monitor their maximum estimated uncertainty. We applied this approach to predictive quantiles, using quantile standard error as the precision measure.

We evaluated adaptive sample size determination using 100 stopping experiments for each model--scenario combination. Each experiment sampled trajectories independently and with replacement from the corresponding model--scenario submission set. We limited each stopping experiment to the corresponding complete-submission trajectory count $N_{ms}$.

We evaluated adaptive stopping at a set of trajectory-count checkpoints $\mathcal{C}$, beginning at 50 and increasing in increments of 50, including the final available trajectory count when necessary. At each checkpoint, we estimated quantile standard errors using 20,000 bootstrap samples. For a monitored set of forecast horizons $H=\{1,\ldots,43\}$ and quantile levels $S$, we determined the stopping count as

\begin{equation}
n^\star(\tau,H, S)
=
\min\left\{
n\in\mathcal{C}:
\max_{(h,q)\in H\times S}
\operatorname{SE}_n(h,q)
\leq\tau
\right\},
\label{eq:joint_stop}
\end{equation}

where $\operatorname{SE}_n(h,q)$ is the standard error of the estimated quantile at probability level $q$ and forecast horizon $h$, calculated from the first $n$ sampled trajectories in each stopping experiment. If no checkpoint satisfied the criterion, we assigned $N_{ms}$ as the stopping count and recorded zero savings. We evaluated trajectory savings across different precision tolerances and monitored quantile sets. The Supplementary Material provides the complete tolerance sweep, quantile-set comparisons, and additional stopping summaries.

\textit{Downstream Ensemble Evaluation.} We assessed whether reducing individual--model trajectory counts changed the resulting multi-model SMH ensembles using a high-savings stopping rule with $\tau=7{,}500$ (2.194 per 100,000) weekly incident hospitalizations and monitored quantiles \(q=0.01\), \(0.025\), \(0.05, 0.10, \ldots, 0.95\) across all 43 forecast horizons. For each stopping experiment under this rule, we reconstructed three ensembles from the stopped model submissions and compared them with ensembles constructed from the corresponding complete submissions. We evaluated an equal-weight quantile median ensemble, an equal-weight linear opinion pool (LOP), and a trimmed LOP. These ensemble methods are described in related SMH work \citep{howertonContextdependentRepresentationBetweenmodel2023,shandrossMultiModelEnsemblesInfectious2026}. We measured absolute differences between stopped and full ensemble quantiles across all 43 horizons, 23 quantile levels (\(q=0.01\), \(0.025\), \(0.05, 0.10, \ldots, 0.95\), \(0.975\), and \(0.99\)), and 100 stopping experiments per scenario.

\subsection{A priori sample size determination based on CDF error}
\label{sec:apriori_sample_size}

A priori sample size determination specifies the number of trajectories required to achieve a chosen level of precision before simulation begins (Figure~\ref{fig:methodology_workflow}C). We considered the maximum absolute difference between an empirical CDF and its underlying population CDF. The Dvoretzky--Kiefer--Wolfowitz (DKW) inequality bounds this error with a specified probability for independent and identically distributed (i.i.d.) observations \citep{dvoretzkyAsymptoticMinimaxCharacter1956,massartTightConstantDvoretzkyKieferWolfowitz1990}.

For a maximum CDF error tolerance $\epsilon$, confidence level $1-\alpha$, and number of CDFs $J$, a sufficient sample size is

\begin{equation}
n \geq
\frac{\ln(2J/\alpha)}{2\epsilon^2}.
\label{eq:dkw_sample_size}
\end{equation}

This sample size ensures that the maximum CDF error does not exceed $\epsilon$ across all $J$ distributions with probability at least $1-\alpha$. We illustrated these requirements for $J=1$, $J=43$, and $J=129$ CDFs at a 95\% confidence level. The Supplementary Material provides the derivation from the DKW inequality and its extension to simultaneous coverage.

We evaluated CDF estimation error in a simulation study using a trajectory simulator that generated 43-week hospitalization trajectories. We generated 35 independent samples of 10,000 trajectories and calculated maximum CDF errors relative to reference distributions estimated from 150,000 trajectories. We evaluated peak magnitude, peak timing, cumulative hospitalization burden, and incident hospitalization distributions at each of the 43 forecast horizons across sample sizes ranging from 50 to 10,000 trajectories. We summarized errors by their median and range across samples and compared them with the corresponding DKW bounds. The Supplementary Material further describes the trajectory simulator and CDF error calculations.

\subsection{Analysis software}
We used R and Python for our analyses. Ensemble reconstruction and visualization used the \path{hubUtils}, \path{hubEnsembles}, \path{CombineDistributions}, and \path{hubVis} R packages \citep{consortiumofinfectiousdiseasemodelinghubsSoftwarePlatformCollaborative2026,shandrossMultiModelEnsemblesInfectious2026,howertonContextdependentRepresentationBetweenmodel2023}.

\section{Results}
\label{sec:results}

\subsection{Quantile uncertainty varies across SMH models}

Quantile standard errors varied substantially across models, scenarios, horizons, and quantiles, as illustrated for Scenario A in Figure~\ref{fig:fullN} (see Supplementary Material for Scenarios B and C). Across the 33 model--scenario combinations, median standard errors across the 43 horizons varied widely: for $q=0.50$, 6.5--599.3 (0.0019--0.1753 per 100,000); for $q=0.90$, 30.3--968.8 (0.0089--0.2835 per 100,000); for $q=0.95$, 32.8--1143.4 (0.0096--0.3345 per 100,000); and for $q=0.975$, 40.0--1370.9 (0.0117--0.4011 per 100,000) weekly incident hospitalizations. These findings show that neither a common trajectory count nor a common quantile level guarantees the same numerical precision across submissions. 

\subsection{Sparsity, quantile level, and sample size explain variation in quantile uncertainty}

The observed heterogeneity in quantile standard errors is consistent with classical quantile sampling theory. The theory-derived predictor $\widehat s(q)\sqrt{q(1-q)/N_{ms}}$ accounted for 91\% of the observed variation in quantile standard error ($R^2=0.9099$). The fitted relationship had intercept 9.92 incident hospitalizations (0.0029 per 100,000) and slope 0.9534. Absolute predictive magnitude added only $\Delta R^2=0.00021$. Sensitivity to the sparsity estimate and model comparisons are reported in the Supplementary Material.

\begin{figure}[!htbp]
\centering
\includegraphics[width=\textwidth]{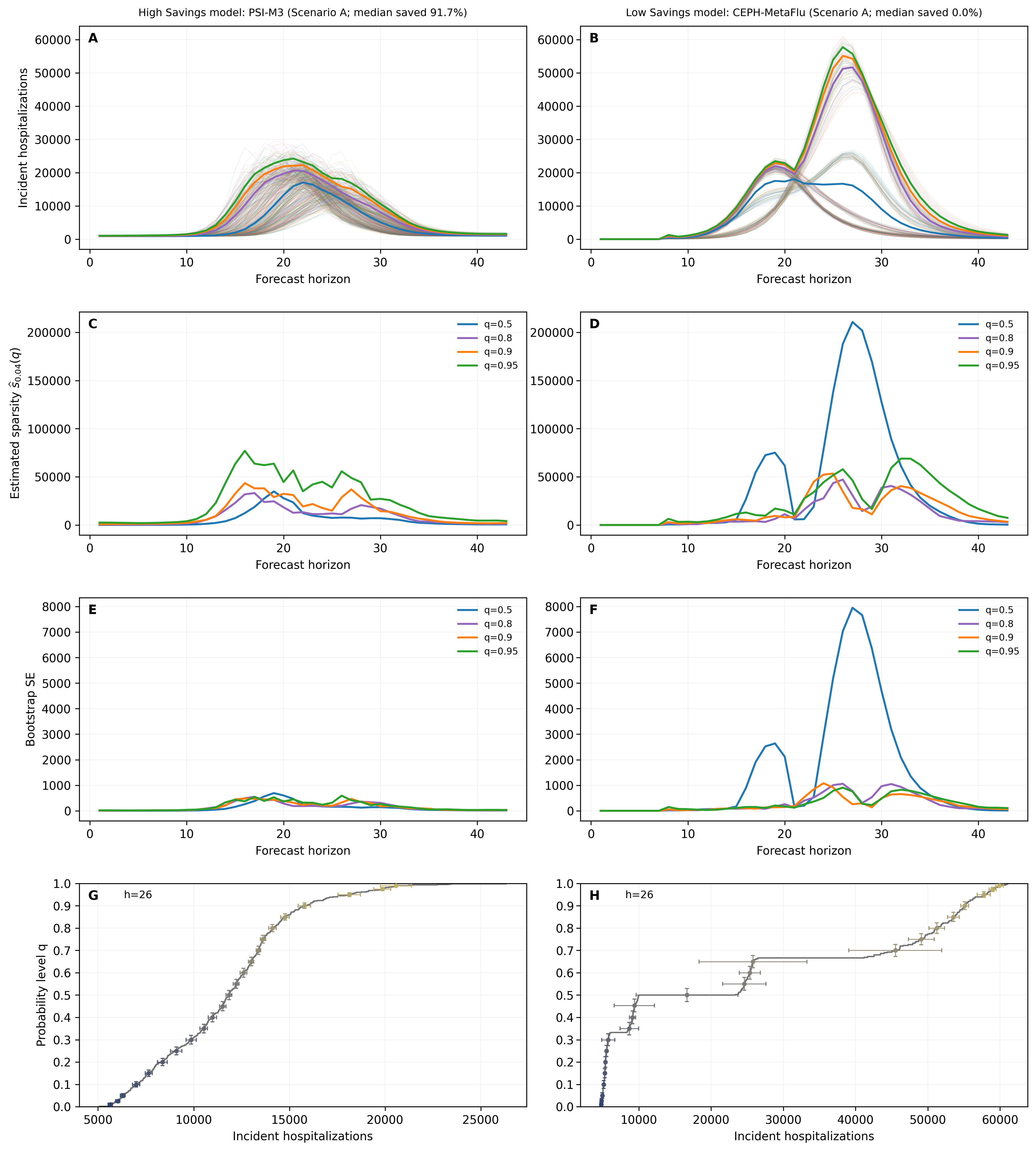}
\caption{Representative high- and low-savings models illustrating the relationship between trajectory structure, quantile sparsity, and pointwise quantile and CDF standard error.
(A--B) Submitted trajectories and pointwise quantiles at $q=0.50$, $0.80$, $0.90$, and $0.95$.
(C--D) Finite-difference quantile sparsity estimates. %$\widehat{s}_{0.04}(q)$.
(E--F) Standard errors of the corresponding quantiles. %Dashed lines shows % two-state gap-scale reference $(b-a)\sqrt{\widehat p(1-\widehat p)}$ at horizons where the empirical interpolated quantile falls strictly between adjacent observed outcomes $a<b$. %Here $\widehat p$ is the fraction of 2,000 auxiliary bootstrap quantiles lying above the midpoint of that adjacent pair; the reference is diagnostic, not a general theoretical standard error or a test for zero density.
(G--H) Empirical CDFs at forecast horizon week 26, with horizontal and vertical error bars representing standard errors of pointwise quantile and CDF estimates, respectively.}
\label{fig:spaghetti_sparsity_se_cdf}
\end{figure}

Representative models illustrate how trajectory structure gives rise to this relationship (Figure~\ref{fig:spaghetti_sparsity_se_cdf}). A high-savings submission exhibited relatively low quantile sparsity and low quantile standard errors throughout the projection horizons. In contrast, a low-savings submission exhibited pronounced increases in quantile sparsity at specific horizons, accompanied by corresponding increases in quantile standard errors. 

\subsection{Adaptive sample size determination adjusts trajectory count to uncertainty tolerance}
 
Our stopping experiments showed that trajectory savings depended jointly on the quantile standard error tolerance and the monitored quantile set (see Supplementary Material). More permissive tolerances allowed earlier stopping, whereas extending the precision requirement farther into the predictive tails increased trajectory requirements.

The representative high-savings stopping rule ($\tau=7{,}500$ weekly incident hospitalizations; 2.194 per 100,000) yielded median trajectory savings of 72.2\% and a median stopping count of 100 trajectories across 100 stopping experiments for each of 33 model--scenario pairs. The precision criterion was satisfied within the available trajectory budget in 74.2\% of experiments, and the interquartile range of trajectory savings was 0\%--83.3\%.

\begin{figure}[p]
\centering
\includegraphics[width=\textwidth]
{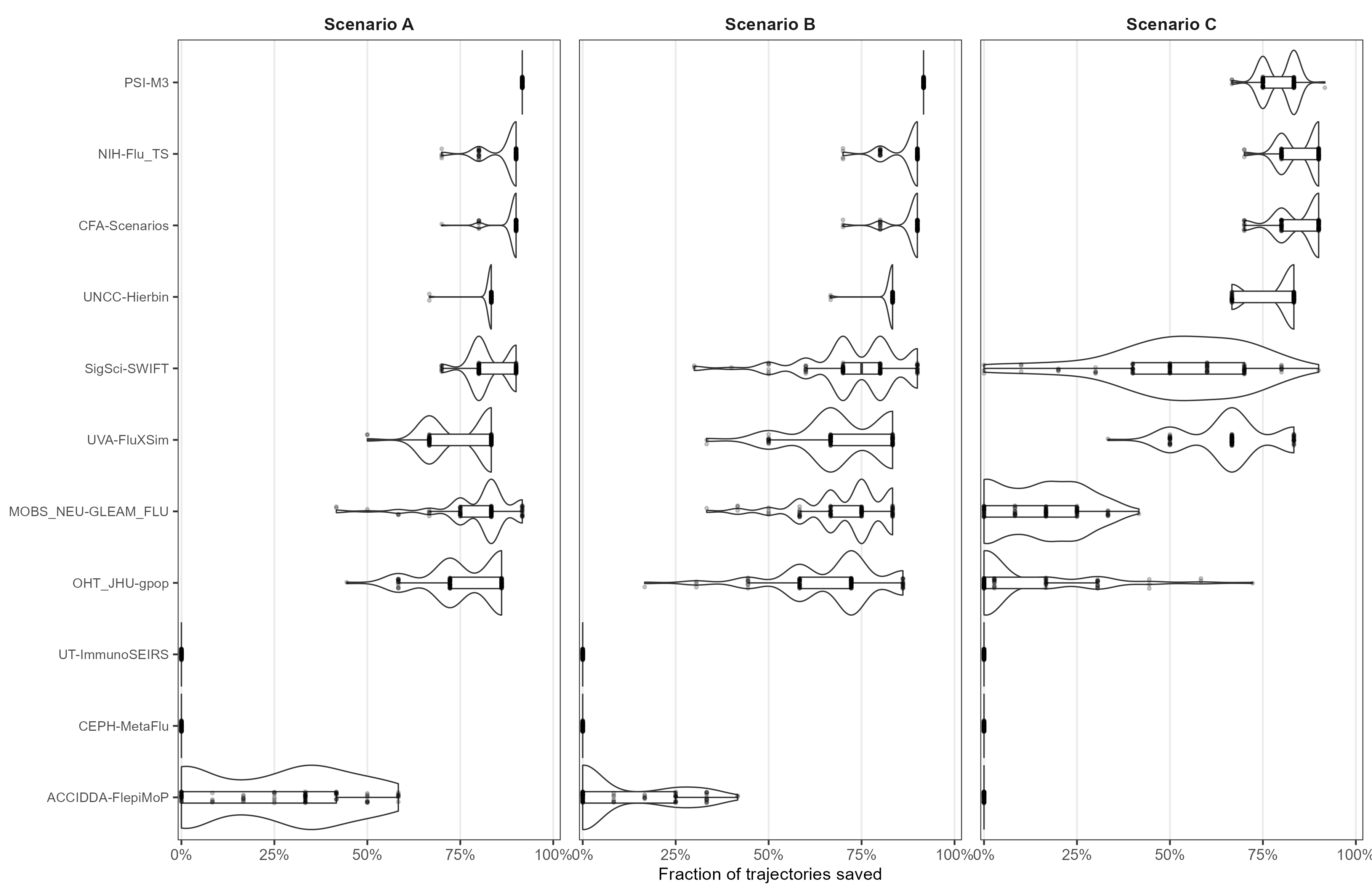}
\caption{Trajectory savings across stopping experiments under the representative high-savings stopping rule. For each model and scenario, violin plots show the distribution of trajectory fraction saved across 100 stopping experiments; boxplots summarize the median and interquartile range, and points show experiment-level values. The stopping rule required quantile standard error no greater than 7,500 hospitalizations across all forecast horizons and monitored quantiles through $q=0.95$. Experiments that did not satisfy the criterion before the complete submitted trajectory count contribute zero savings.}
\label{fig:replay_savings_by_model}
\end{figure}

Figure~\ref{fig:replay_savings_by_model} shows marked differences in savings among individual models under this operating rule. Some models consistently satisfied the precision criterion after relatively few trajectories, others satisfied it only after using most of their available trajectories, and others did not satisfy it within the available trajectory count. Further investigation of low-savings models (ACCIDDA-FlepiMoP, CEPH-MetaFlu, and UT-ImmunoSEIRS) showed that monitored quantiles coinciding with CDF plateaus between adjacent support values $a$ and $b$ exhibited standard errors converging to the nonzero limit $(b-a)/2$ (see Supplementary Material).

Scenario-level differences were also pronounced. Median trajectory savings were 83.3\% under scenario A (business-as-usual vaccine coverage), 75.0\% under scenario B (35\% lower coverage among people younger than 65 years), and 50.0\% under scenario C (no vaccination).

\subsection{Reduced trajectory counts produce limited changes in downstream ensemble projections}

We reconstructed the three ensemble distributions using submissions stopped under the high-savings stopping rule and compared them with the corresponding full-trajectory ensembles. Across scenarios, median absolute stopped--versus--full deviations ranged from 58.1 to 60.9 (0.0170--0.0178 per 100,000) incident hospitalizations for the untrimmed LOP, 50.9 to 53.0 (0.0149--0.0155 per 100,000) for the trimmed LOP, and 82.0 to 87.7 (0.0240--0.0257 per 100,000) for the quantile-median ensemble. Corresponding 95th-percentile absolute deviations were 1,131.3--1,363.8 (0.331--0.399 per 100,000) incident hospitalizations for the untrimmed LOP, 1,146.1--1,415.2 (0.335--0.414 per 100,000) for the trimmed LOP, and 1,981.3--2,699.7 (0.580--0.790 per 100,000) for the quantile-median ensemble.

\begin{figure}[p]
\centering
\includegraphics[width=\textwidth]{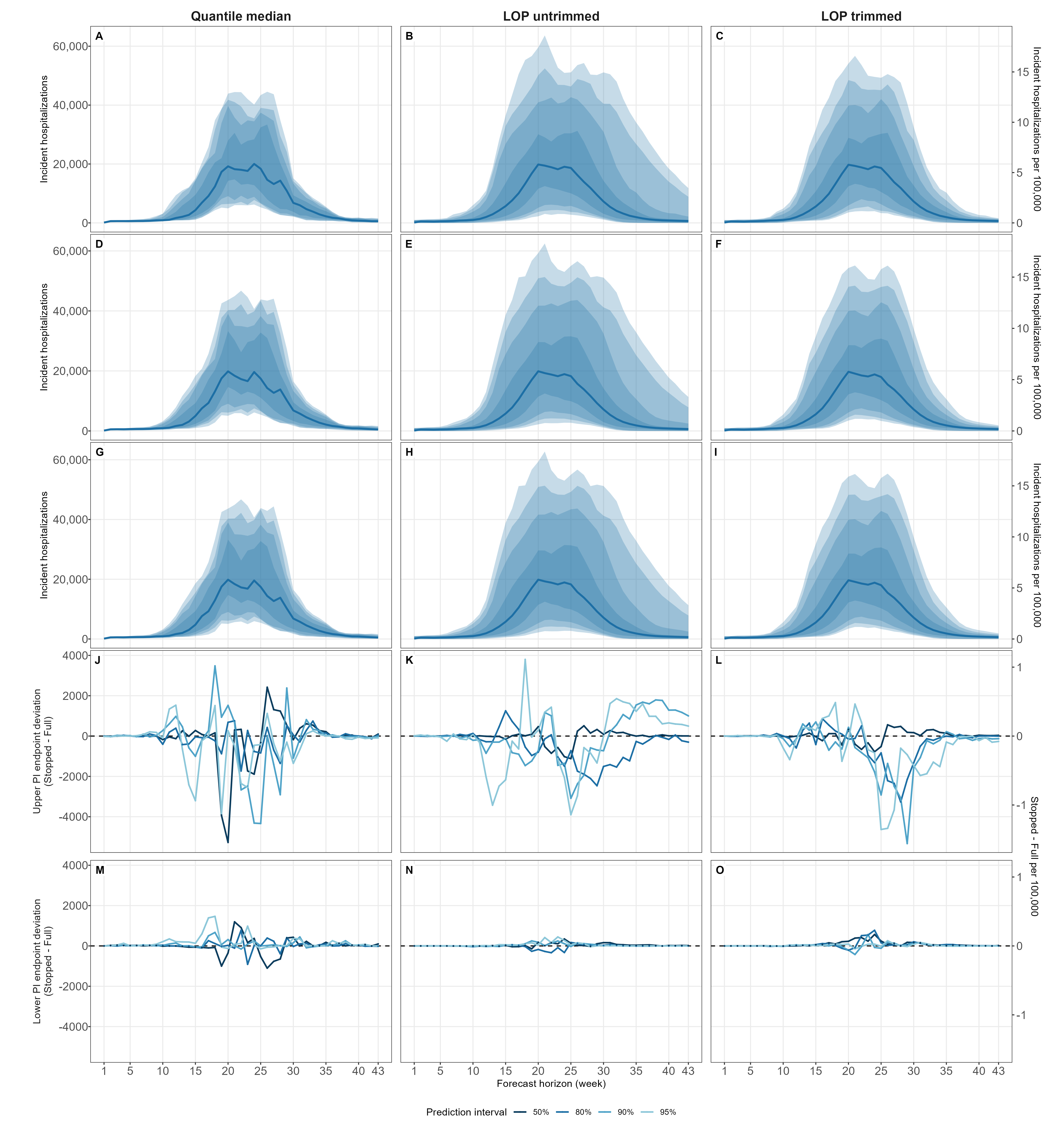}
\caption{Ensemble comparison for one selected Scenario A stopping experiment using the representative stopping rule ($\tau=7{,}500$ hospitalizations; 2.194 per 100,000). Columns show the equal-weight quantile median, untrimmed linear opinion pool (LOP), and exterior-CDF-trimmed LOP ($n_{\mathrm{trim}}=2$). The first three rows show the stopped, full, and official SMH ensembles, respectively, with medians and 50\%, 80\%, 90\%, and 95\% prediction intervals. The official ensembles use team-submitted quantiles when available (from MOBS\_NEU-GLEAM\_FLU and NIH-Flu\_TS in this round). Our reconstructions derive quantiles from submitted trajectories. The bottom two rows show stopped-minus-full deviations in upper and lower interval endpoints, isolating the effects of early stopping. The right-hand vertical axes express hospitalizations per 100,000 population.}
\label{fig:validation}
\end{figure}

Figure~\ref{fig:validation} illustrates the stopped and full predictive distributions for one selected Scenario~A stopping experiment. Across the quantile-median, untrimmed LOP, and trimmed LOP ensembles, the stopped and full distributions closely overlapped over most of the 43-week projection horizon, including their 50\%, 80\%, 90\%, and 95\% central prediction interval bounds. 

\subsection{A priori sample size determination bounds CDF estimation error for public health outcomes}

\begin{figure}[p]
\centering
\includegraphics[width=\textwidth]{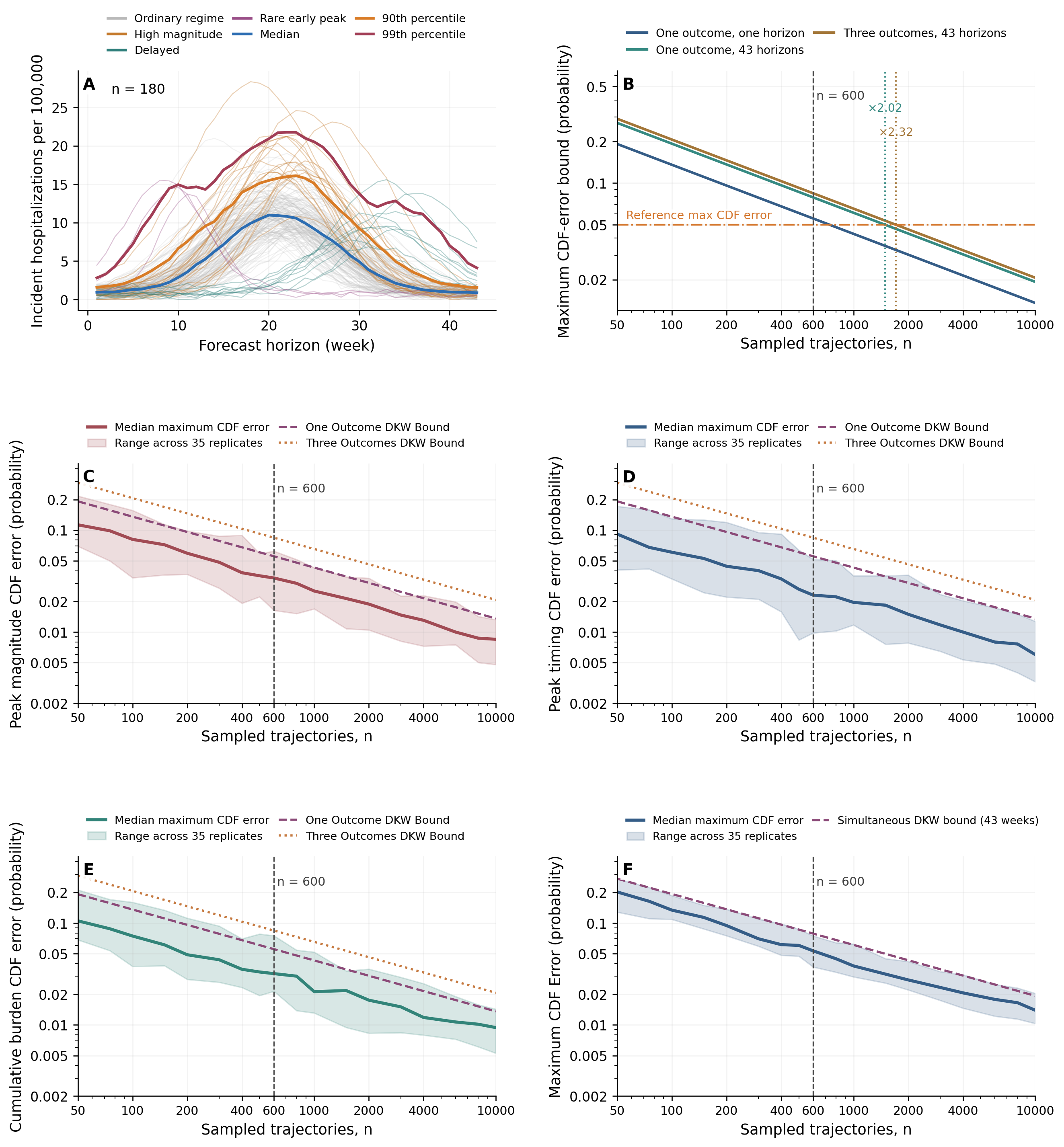}
\caption{CDF estimation precision in epidemic simulations.
(A) Simulated epidemic trajectories and pointwise predictive quantiles.
(B) Dvoretzky--Kiefer--Wolfowitz (DKW) bounds at 95\% confidence for different simultaneous coverage requirements. The line at $n=600$ marks the maximum SMH submission size; the other vertical lines indicate sample sizes relative to the single-CDF requirement of 738 trajectories for a maximum CDF error bound of 0.05.
(C--E) Median and range of maximum CDF errors across 35 simulation replicates for peak magnitude, peak timing, and cumulative burden, compared with one- and three-outcome DKW bounds.
(F) Median and range of maximum CDF error across 35 simulation replicates for 43 weekly hospitalization distributions, compared with the simultaneous 43-CDF DKW bound.}
\label{fig:toy_dkw}
\end{figure}

The DKW inequality gives a maximum CDF-error bound that decreases proportionally to $n^{-1/2}$ at a fixed confidence level $1-\alpha$. Simultaneous coverage across additional distributions increases the multiplicative constant without changing this convergence rate (Figure~\ref{fig:toy_dkw}B). At a confidence level of 0.95, a maximum CDF-error bound of 0.05 requires 738 trajectories for a single CDF, 2.02 times as many for 43 CDFs, and 2.32 times as many for 129 CDFs.

In our simulation study, observed maximum CDF discrepancies relative to the 150,000-trajectory reference distributions decreased with increasing sample size for peak magnitude, peak timing, and cumulative hospitalization burden (Figure~\ref{fig:toy_dkw}C--E). At 600 trajectories, median errors across 35 independent replicates were 0.0339, 0.0230, and 0.0319, respectively. At 10,000 trajectories, these decreased to 0.0085, 0.0060, and 0.0094. The empirical errors were generally smaller than the corresponding DKW bounds, consistent with their role as distribution--free upper bounds.  

Maximum CDF error across the 43 weekly marginal hospitalization distributions similarly decreased with increasing sample size (Figure~\ref{fig:toy_dkw}F). The median decreased from 0.0533 (range: 0.0371--0.0748) at 600 trajectories to 0.0139 (range: 0.0103--0.0204) at 10,000 trajectories. These results illustrate convergence in both selected trajectory-derived outcomes and the weekly marginal predictive distributions.

\section{Discussion}
\label{sec:discussion}

% \subsection{Principal findings}

Quantile estimation precision varied substantially across influenza models, scenarios, forecast horizons, and quantile levels, demonstrating that a common trajectory count does not imply a common level of numerical precision. This heterogeneity was consistent with classical quantile sampling theory: local quantile sparsity translates probability-level sampling variability into outcome-scale uncertainty \citep{serflingApproximationTheoremsMathematical1980,tukeyWHICHPARTSAMPLE1965}. Under standard regularity conditions, quantile sparsity and sample size therefore provide a basis for predicting quantile standard errors and anticipating the simulation effort needed to achieve a specified precision. At empirical CDF plateaus, however, quantile standard errors converged to nonzero limits, demonstrating that additional trajectories do not necessarily improve quantile precision indefinitely, even as CDF estimation becomes more precise. This is consistent with theoretical results on sample quantile oscillation at nonunique population quantiles \citep{ramachandramurtyCommentsQuantilesOrder1973}.

Adaptive sample size determination accommodated this heterogeneity by allowing different models to stop at different trajectory counts under the same quantile precision requirements. Lower uncertainty tolerances and monitoring more extreme quantiles (e.g., 0.99) increased trajectory requirements, sometimes preventing the precision criterion from being satisfied within the available submission sizes of 300--600 trajectories. Nevertheless, the representative high--savings stopping rule achieved median trajectory savings of 72.2\% while generally preserving close agreement between stopped and full--submission ensembles. Trajectory savings also decreased across scenarios with lower vaccination coverage, indicating that reduced vaccination was associated with greater quantile uncertainty and increased simulation requirements. The SMH's matched parameter scenario design strengthens this interpretation by controlling parameter variation across vaccination scenarios.

Our simulation study demonstrated a complementary approach to sample size determination based on CDF estimation precision. Distribution--free CDF bounds \citep{dvoretzkyAsymptoticMinimaxCharacter1956, massartTightConstantDvoretzkyKieferWolfowitz1990} provide a priori sample size requirements for specified error tolerances and confidence levels, including simultaneous coverage across multiple outcomes and forecast horizons. CDF error bounds decrease at a rate proportional to $n^{-1/2}$ for fixed $J$ and $\alpha$, while the required sample size grows logarithmically with the number of distributions $J$ and the inverse failure probability $1/\alpha$ for a fixed error tolerance $\epsilon$. Empirical CDF errors decreased with increasing trajectory count, consistent with these theoretical bounds. These guarantees remain applicable to i.i.d. samples even when quantile standard errors do not vanish, since CDF estimation error can continue decreasing despite persistent quantile uncertainty. A priori sample size determination therefore provides an alternative when precise estimation of particular quantiles is difficult, when CDF estimation is itself the objective, when trajectories are intended for broader downstream reuse, or when generating additional trajectories is computationally inexpensive.

Overall, these findings demonstrate how modelers can determine simulation sample sizes either adaptively or a priori, tailoring computational effort to the precision required for downstream applications and reuse of simulation outputs.

\subsection{Recommendations for epidemiological simulation practice}

Before simulation, individual modelers should specify their downstream quantities of interest, precision measures, and uncertainty tolerances. For adaptive sample size determination, these specifications include the monitored statistics and forecast horizons, uncertainty tolerances in the statistics' native units (e.g., incident hospitalizations), initial trajectory count, evaluation checkpoints, and maximum trajectory budget. For a priori sample size determination, modelers should specify the CDF error tolerance $\epsilon$, confidence level $1-\alpha$, and number of distributions $J$ requiring simultaneous coverage.

When coordinating multiple models, SMHs can establish common precision objectives and reporting requirements while allowing participating teams to select their own trajectory--generation procedures, precision estimators, and evaluation checkpoints. Hubs should request documentation of these procedures, the resulting trajectory counts, and achieved precision to support interpretation and comparison across models.

We recommend adaptive sample size determination when the analysis targets specific statistics and a priori sample size determination when it requires precise distribution estimation. Modelers can also combine these approaches, stopping simulation when either precision criterion is satisfied. When combined with adaptive stopping, the a priori DKW sample size bound serves as a principled maximum trajectory count, even when quantile standard errors remain large because of sparse regions or CDF plateaus. Modelers should report the resulting trajectory count and which criterion was satisfied, since meeting either precision requirement does not necessarily imply that the other was met.

Modelers and SMHs anticipating broader reuse of simulation outputs should consider precision requirements beyond their immediate analyses \citep{sherrattCharacterisingInformationGains2024}. A trajectory count sufficient for selected statistics may provide inadequate precision for other statistics examined in subsequent analyses. We therefore recommend prioritizing a priori CDF precision across multiple outcomes and forecast horizons using Eq.~\ref{eq:dkw_sample_size} when broad reuse is anticipated or generating additional trajectories is computationally inexpensive, even if adaptive stopping would permit earlier termination.

\subsection{Sampling assumptions and applicability across models}

Adaptive sample size determination requires representative cumulative trajectory samples at successive evaluation checkpoints and precision estimators appropriate to the trajectory--generation procedure. The nonparametric bootstrap used here assumes i.i.d. trajectories. The DKW inequality similarly assumes i.i.d. observations for each CDF, with each trajectory contributing one observation per outcome and forecast horizon, while allowing dependence across outcomes and horizons within a trajectory.

To satisfy the i.i.d. assumption, modelers can generate trajectories through independent stochastic realizations of a model, independent draws of uncertain model inputs, or both. Models using calibrated parameter sets, parameter grids, or systematic sweeps can generate i.i.d. trajectories by assigning probabilities to these inputs and sampling independently. Models involving spatial aggregation (e.g., combining state-level projections into national projections) or multiple submodels can also generate i.i.d. trajectories by independently repeating the complete simulation and aggregation procedure.

For other trajectory--generation procedures, modelers must account for their sampling properties when estimating precision. Established approaches include variance estimation for stratified sampling and other variance-reduction techniques \citep{chu_confidence_2012}, Latin hypercube sampling \citep{dong_quantile_2017}, importance sampling \citep{liu_convergence_2012}, Markov chain Monte Carlo \citep{doss_markov_2014}, and randomized quasi-Monte Carlo \citep{kaplan_randomized_2019}. These approaches may support adaptive sample size determination when successive trajectory samples remain representative and precision is evaluated using estimators and checkpoints appropriate to the sampling design.

\subsection{Limitations and future directions}

For our empirical stopping experiment, we sampled with replacement from trajectory sets submitted to the SMH rather than generating new trajectories from the underlying models. Consequently, our uncertainty estimates characterize sampling from the empirical submitted distributions, while our stopped ensemble comparisons measure deviations relative to full-submission references.

Beyond these limitations of retrospective evaluation, our first crossing quantile standard error stopping rule may stop prematurely when estimated uncertainty temporarily falls below the specified tolerance. Future stopping rules could instead use confidence sequence widths to provide time-uniform coverage guarantees under sequential monitoring \citep{howardSequentialEstimationQuantiles2022}.

Finally, our empirical analysis covers one influenza SMH round and national hospitalization projections. Evaluations across other pathogens, geographic scales, demographic groups, and outcomes would help establish the broader applicability of these approaches. Future work should investigate how model--specific quantile and CDF uncertainty propagates through ensemble construction and how ensemble methods can account for this uncertainty.

% =========================
% Main-text figure sequence
% =========================

\begin{figure}[p]
\centering
\includegraphics[width=\textwidth]{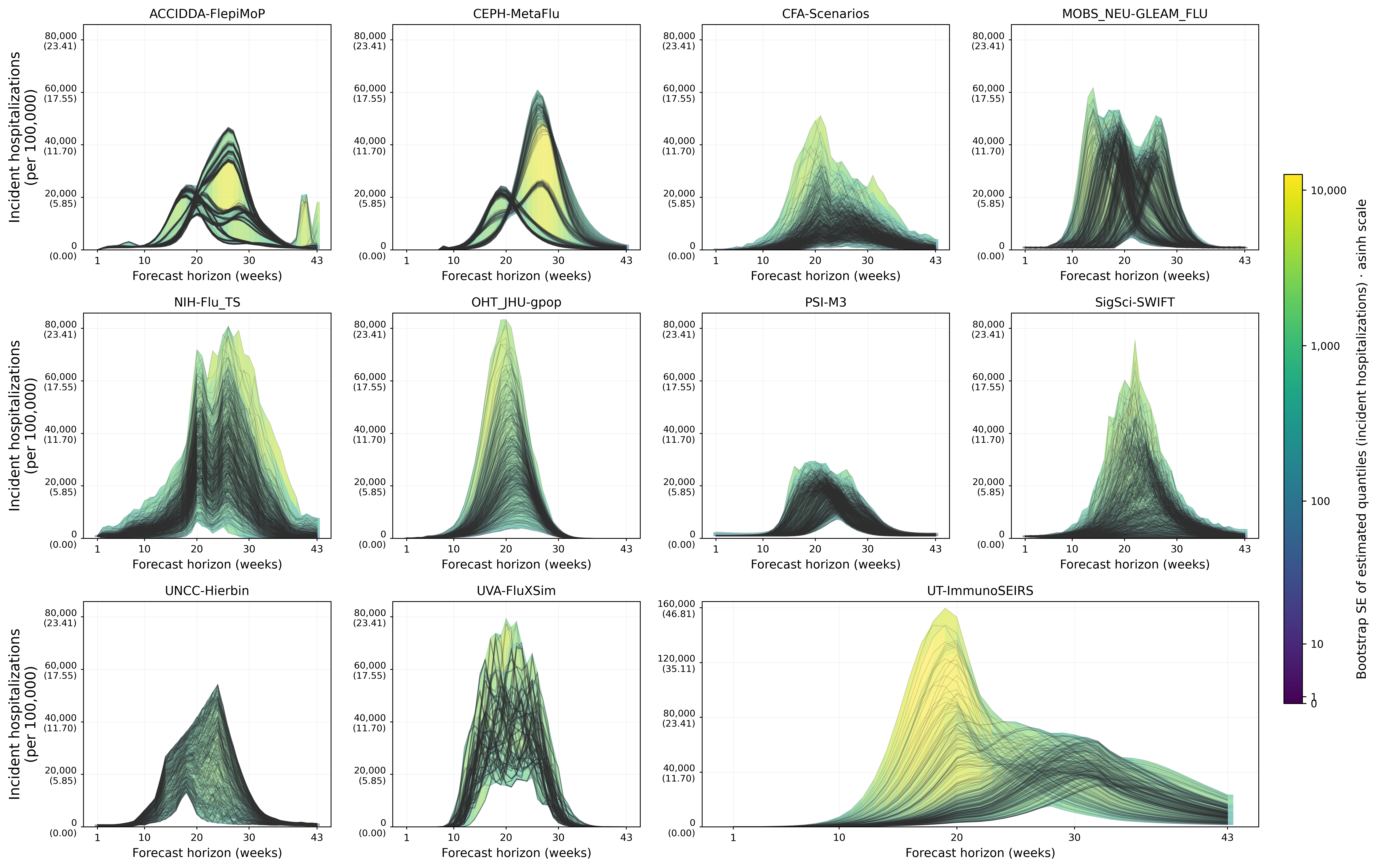}
\caption{Submitted trajectories and quantile standard errors for Scenario A (business-as-usual). Each panel shows an individual model submission, with all trajectories overlaid in gray on quantile fans spanning the observed sample minimum ($q=0$) through maximum ($q=1$), with 99 interior centiles. Forecast horizon (weeks) is shown on the horizontal axis and weekly U.S. national incident hospitalizations on the vertical axis. Within each fan, color represents the quantile standard error of the corresponding estimated quantile, displayed using a shared inverse hyperbolic sine (asinh) color scale across models. All panels except UT-ImmunoSEIRS share a common hospitalization axis; UT-ImmunoSEIRS uses a separate scale to accommodate its larger predictions. Vertical-axis tick labels report hospitalization counts with corresponding rates per 100,000 population in parentheses.}
\label{fig:fullN}
\end{figure}

% Original directory:
% prospective_bootstrap_se_joint_sweep/paper_replay_fraction_saved_by_model/

% Original directory: results_raw_quantile_heterogeneity/model_to_ensemble_mc_propagation_OFFICIAL_BATCHED/paper_boxjitter_model_to_ensemble/
% \begin{figure}[p]
% \centering
% \includegraphics[width=0.32\textwidth]{figures/FIG_scenario_faceted_Scenario_A.png}\hfill
% \includegraphics[width=0.32\textwidth]{figures/FIG_scenario_faceted_Scenario_B.png}\hfill
% \includegraphics[width=0.32\textwidth]{figures/FIG_scenario_faceted_Scenario_C.png}
% \caption{Propagation of finite-trajectory uncertainty from one focal model to official-style ensemble quantiles. One focal model is resampled at a time while all non-focal models remain fixed at their full-submission quantiles; the ensemble is rebuilt for each focal-model bootstrap replicate. The plotted fluctuation is the standard deviation of the resulting ensemble quantile and therefore isolates the ensemble Monte Carlo uncertainty attributable to the focal model.}
% \label{fig:propagation}
% \end{figure}

\section{Code and Data Availability}
\label{sec:code_data}
The influenza SMH trajectory submissions and associated model metadata analyzed in this study are publicly available in the MIDAS Network's Flu SMH repository at a historical commit (January 26, 2026): \url{https://github.com/midas-network/flu-scenario-modeling-hub/tree/dc81b85485dd4e268a8be4ef7a87d78cee294a01}. Code for the quantile uncertainty analyses, quantile-sampling comparisons, adaptive stopping evaluation, ensemble reconstruction, and simulation study is available at \url{https://github.com/bpanny/epi-sim-precision}.

\section*{CRediT authorship contribution statement}

\textbf{Benjamin Panny:} Conceptualization, Data curation, Formal analysis, Investigation, Methodology, Software, Validation, Visualization, Writing -- original draft, Writing -- review \& editing. \textbf{M. Amin Rahimian:} Conceptualization, Formal analysis, Investigation, Methodology, Project administration, Resources, Supervision, Writing -- review \& editing. \textbf{Praveen Kumar:} Conceptualization, Formal analysis, Investigation, Methodology, Software, Supervision, Writing -- review \& editing. \textbf{Harry Hochheiser:} Conceptualization, Funding acquisition, Investigation, Methodology, Project administration, Resources, Supervision, Writing -- review \& editing.

\section*{Funding}
This work was supported by the National Institutes of Health [grant numbers R24GM153920 and OT2OD032644].

\section*{Acknowledgments}
We thank Srini Venkatramanan for helpful discussions and Lucie Contamin for guidance on reproducing the SMH ensemble construction procedures. 

\section*{Declaration of generative AI and AI-assisted technologies in the manuscript preparation process}

The authors used ChatGPT to assist with drafting and revising the manuscript through an iterative, author-directed process. The authors reviewed and edited the resulting content as needed, and take full responsibility for the content of the manuscript.

\bibliographystyle{elsarticle-harv}
\bibliography{references}

\end{document}

\begin{frontmatter}

\title{Supplementary Material for ``Precision-Based Sample Size Determination for Epidemiological Simulations''}

\author[isp]{Benjamin Panny\corref{cor1}}
\ead{bmp83@pitt.edu}

\author[isp,ie]{M. Amin Rahimian}
% \ead{rahimian@pitt.edu}

\author[hpm]{Praveen Kumar}
% \ead{prk52@pitt.edu}

\author[isp,dbmi]{Harry Hochheiser}
% \ead{harryh@pitt.edu}

\cortext[cor1]{Corresponding author}

\affiliation[isp]{
    organization={Intelligent Systems Program, School of Computing and Information, University of Pittsburgh},
    city={Pittsburgh},
    state={Pennsylvania},
    country={USA}
}

\affiliation[ie]{
    organization={Department of Industrial Engineering, Swanson School of Engineering, University of Pittsburgh},
    city={Pittsburgh},
    state={Pennsylvania},
    country={USA}
}

\affiliation[hpm]{
    organization={Department of Health Policy and Management, School of Public Health, University of Pittsburgh},
    city={Pittsburgh},
    state={Pennsylvania},
    country={USA}
}

\affiliation[dbmi]{
    organization={Department of Biomedical Informatics, School of Medicine, University of Pittsburgh},
    city={Pittsburgh},
    state={Pennsylvania},
    country={USA}
}

\end{frontmatter}

% Automatically generated table of contents (compile twice to update page numbers).

\tableofcontents
\clearpage

\section{Quantile uncertainty estimation and sparsity calculation}
\label{supp:quantile_theory}

For each model--scenario pair, a nonparametric bootstrap drew $N_{ms}$ complete trajectories with replacement from the submitted trajectories in each of 20,000 replicates. Let $\widehat Q^{(b)}(h,q)$ be the estimated quantile at horizon $h$ and probability $q$ in bootstrap replicate $b$, and let $\overline Q(h,q)$ be the mean across replicates. We calculated the quantile standard error as
\begin{equation}
\widehat{\operatorname{SE}}_{\mathrm{boot}}(h,q)
=\sqrt{\frac{1}{B-1}\sum_{b=1}^{B}\left[\widehat Q^{(b)}(h,q)-\overline Q(h,q)\right]^2},\qquad B=20{,}000.
\end{equation}

We calculated empirical quantiles from the ordered observations, using linear interpolation when the quantile position fell between adjacent order statistics. 

We converted hospitalization counts to rates per 100,000 population using the 2025 U.S. Census population estimate of 341,784,857 \citep{u.s.censusbureauNSTEST2025POPAnnualEstimates2025}.

\section{Quantile uncertainty across vaccination scenarios}
\label{sec:scenario_quantile_uncertainty}

\begin{figure}[H]
\centering
\includegraphics[width=\textwidth]{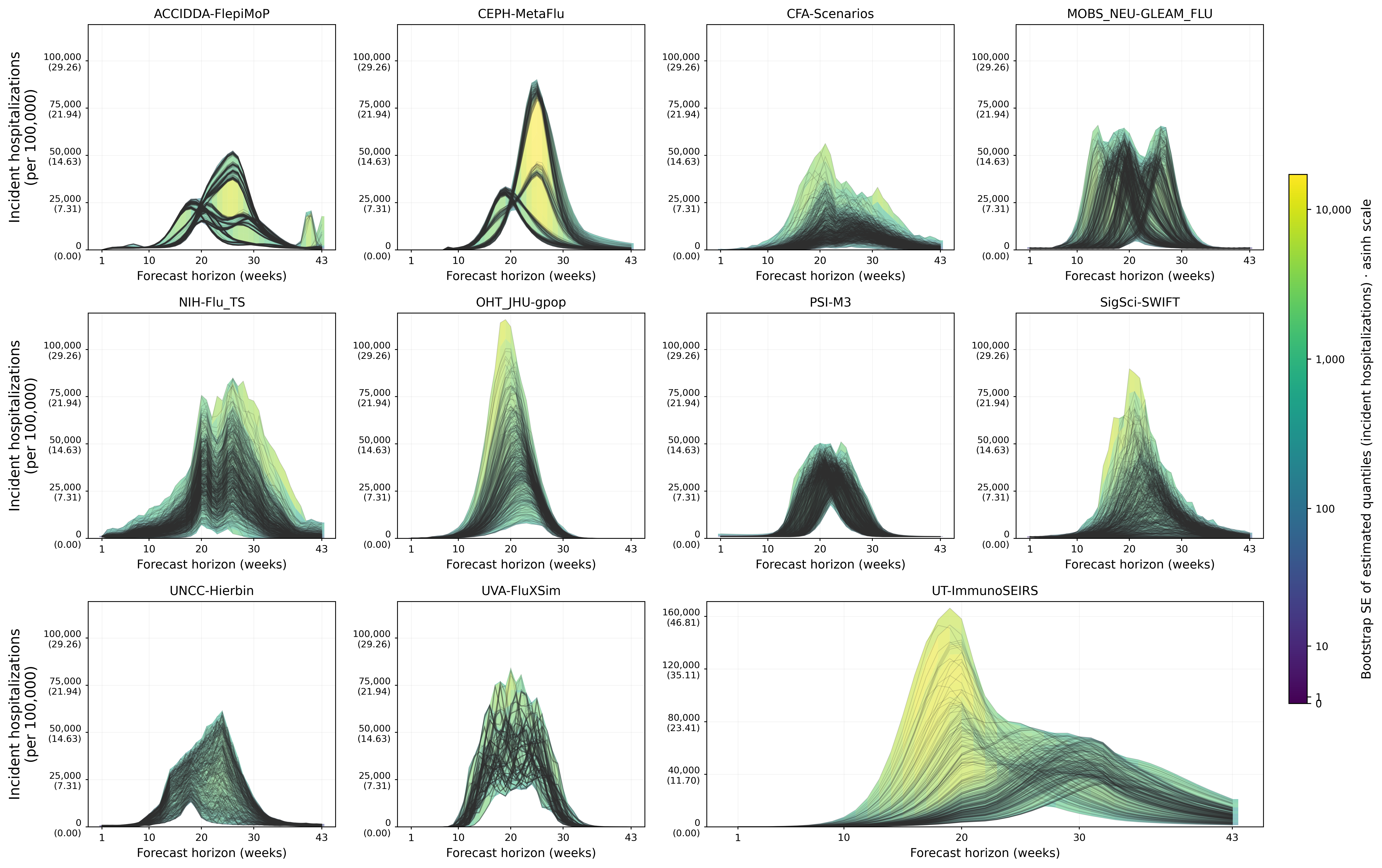}
\caption{Full-submission predictive distributions and quantile standard errors across influenza models under Scenario B (35\% lower vaccination coverage among people younger than 65 years). Figure conventions follow the main-text Scenario A figure.}
\label{fig:fullN_B}
\addcontentsline{toc}{subsection}{Figure \thefigure: Quantile uncertainty under Scenario B}
\end{figure}

\begin{figure}[H]
\centering
\includegraphics[width=\textwidth]{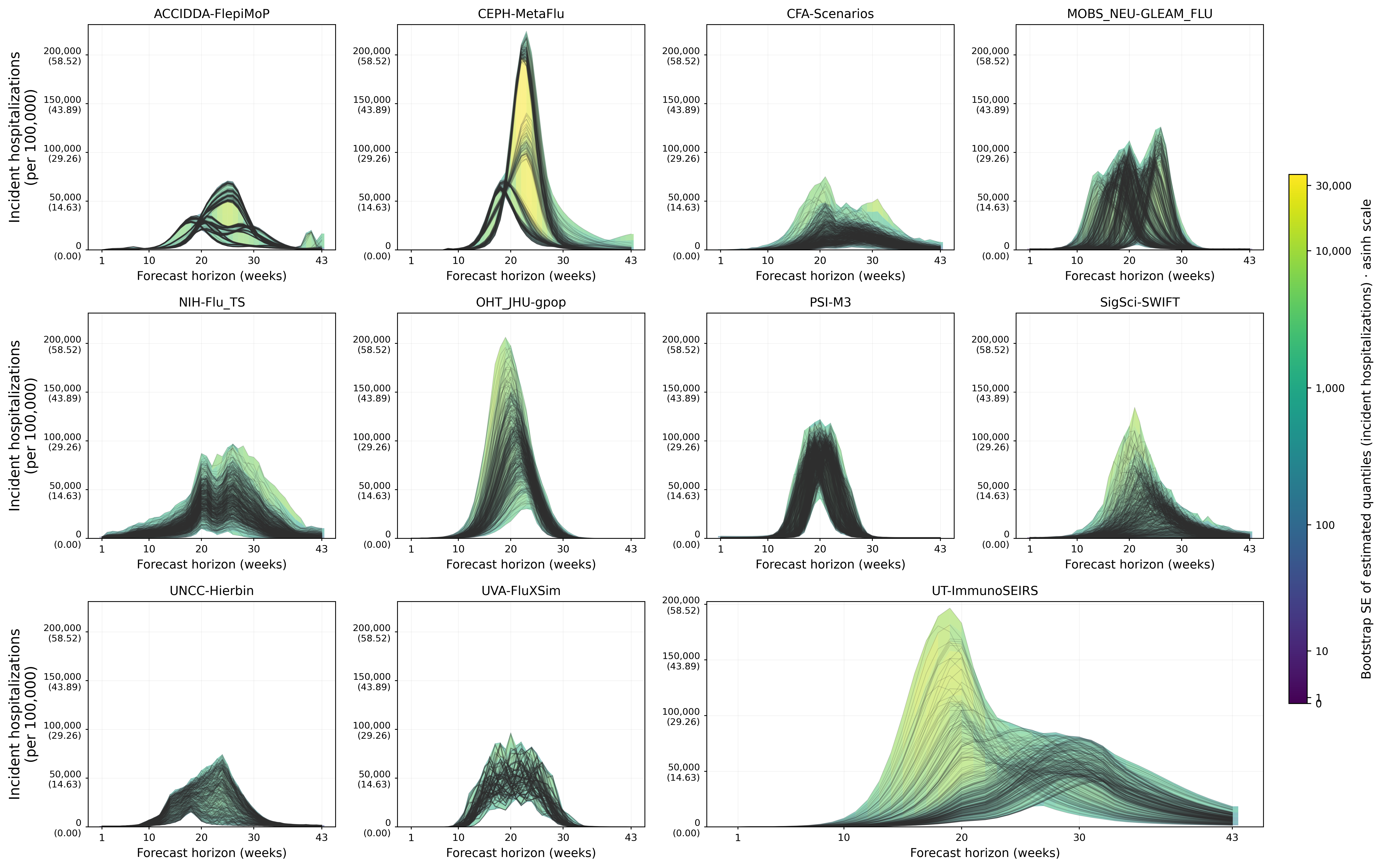}
\caption{Full-submission predictive distributions and quantile standard errors across influenza models under Scenario C (no vaccination). Figure conventions follow the main-text Scenario A figure.}
\label{fig:fullN_C}
\addcontentsline{toc}{subsection}{Figure \thefigure: Quantile uncertainty under Scenario C}
\end{figure}

\section{Sensitivity of the quantile-theory relationship to the sparsity bandwidth}
\label{supp:delta}

We evaluated the classical quantile sampling relationship by estimating local quantile sparsity from the empirical distribution at each horizon using a centered finite difference. For a half-width $\delta$, we set $d(q,\delta)=\min\{\delta,q,1-q\}$ and calculated
\begin{equation}
\widehat s_{\delta}(h,q)=
\frac{\widehat Q(h,q+d(q,\delta))-\widehat Q(h,q-d(q,\delta))}{2d(q,\delta)}.
\label{eq:supp_sparsity}
\end{equation}
For each half-width $\delta$, the theory-derived standard error predictor was
\begin{equation}
\widehat P_\delta(h,q)=\widehat s_\delta(h,q)\sqrt{\frac{q(1-q)}{N_{ms}}}.
\label{eq:supp_theory_predictor}
\end{equation}
We used $\delta=0.04$ for the main comparison and evaluated the correspondence with quantile standard errors at 23 quantile levels (\(q=0.01\), \(0.025\), \(0.05, 0.10, \ldots, 0.95\), \(0.975\), and \(0.99\)) across 43 horizons and all model--scenario pairs. The regression comparisons summarize empirical consistency with the quantile sampling relationship. %; horizon--quantile cells share model--scenario distributions and are not independent observations.

Table~\ref{tab:delta_sensitivity} reports the calibration of the theory-derived predictor (Equation~\ref{eq:supp_theory_predictor})
against the observed full-submission quantile standard error across all 32,637 model--scenario--horizon--quantile cells. The primary bandwidth, $\delta=0.04$, had the highest $R^2$ among the evaluated values, with a fitted slope closest to the identity relationship. Adding absolute predictive magnitude at this bandwidth increased $R^2$ by only 0.00021.

\begin{table}[H]
\centering
\caption{Sensitivity of the quantile-theory relationship to the finite-difference half-width $\delta$. $\Delta R^2$ is the increase from adding absolute predictive magnitude to a model already containing the theory-derived predictor.}
\label{tab:delta_sensitivity}
\addcontentsline{toc}{subsection}{Table \thetable: Sensitivity to sparsity bandwidth}
\begin{tabular}{rrrrrr}
\toprule
$\delta$ & $n$ & $R^2$ & Intercept & Slope & $\Delta R^2$ magnitude \\
\midrule
0.01 & 32,637 & 0.6430 & 170.1 & 0.640 & 0.08029 \\
0.015 & 32,637 & 0.7480 & 97.5 & 0.817 & 0.03103 \\
0.02 & 32,637 & 0.8651 & 82.0 & 0.815 & 0.01989 \\
0.025 & 32,637 & 0.8762 & 51.5 & 0.872 & 0.00907 \\
0.03 & 32,637 & 0.8792 & 32.6 & 0.920 & 0.00431 \\
0.04 & 32,637 & 0.9099 & 9.9 & 0.953 & 0.00021 \\
0.05 & 32,637 & 0.8959 & 1.8 & 0.944 & 0.00002 \\
\bottomrule
\end{tabular}
\end{table}

\begin{figure}[H]
\centering
\includegraphics[width=\textwidth]{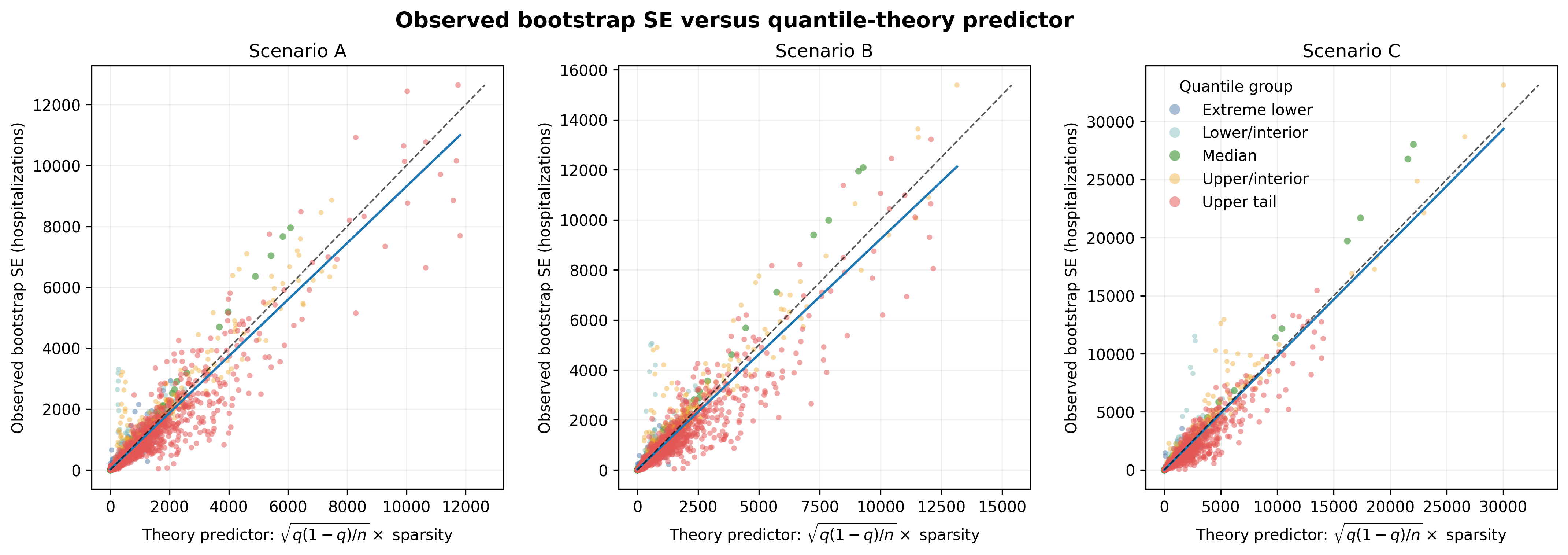}
\caption{Observed full-submission quantile standard error versus the quantile-theory predictor across all 23 analyzed quantiles. Local quantile sparsity was estimated from the completed empirical trajectory distribution using a centered finite-difference neighborhood with $\delta=0.04$, and the theory-derived predictor was $\widehat s(q)\sqrt{q(1-q)/N_{ms}}$. Points represent model--scenario--horizon--quantile cells and are grouped into five quantile regions for visualization: extreme lower (0.01--0.10), lower/interior (0.15--0.45), median (0.50), upper/interior (0.55--0.85), and upper tail (0.90--0.99). The dashed line denotes the identity relationship between predicted and observed standard error, and the solid line shows the empirical linear fit. Quantile standard error is expressed on the hospitalization scale. The vertical axes show quantile standard error as weekly U.S. national incident hospitalization counts; 1,000 incident hospitalizations corresponds to 0.293 per 100,000 population using the July 1, 2025 U.S. Census estimate.}
\label{fig:theory_proxy}
\addcontentsline{toc}{subsection}{Figure \thefigure: Observed versus theory-predicted quantile standard error}
\end{figure}

\section{Comparison of explanatory models}
\label{supp:model_comparison}

% Original: results_raw_quantile_heterogeneity/quantile_se_explanation/14_observed_se_vs_theory_proxy_ALL23Q_delta004_GROUPED.png

Table~\ref{tab:model_comparison} summarizes ordinary least-squares comparisons at the primary bandwidth $\delta=0.04$. Absolute predictive magnitude alone and local sparsity alone explained substantially less variation in quantile standard error than the theory-derived predictor. Adding magnitude after the theory-derived predictor produced little additional explained variation, including after adjustment for model, scenario, and quantile.

\begin{table}[H]
\centering
\caption{Model comparison for quantile standard error at $\delta=0.04$. $\Delta R^2$ is shown only for models that add absolute predictive magnitude to the corresponding theory-based model.}
\label{tab:model_comparison}
\addcontentsline{toc}{subsection}{Table \thetable: Comparison of explanatory models}
\small
\setlength{\tabcolsep}{4pt}
\begin{tabularx}{\textwidth}{>{\raggedright\arraybackslash}Xrr}
\toprule
Model & $R^2$ & $\Delta R^2$ from magnitude \\
\midrule
Absolute predictive magnitude & 0.3970 & -- \\
Local quantile sparsity & 0.4733 & -- \\
Theory-derived predictor & 0.9099 & -- \\
Theory-derived predictor + magnitude & 0.9101 & 0.00021 \\
Theory-derived predictor + scenario\newline
+ model & 0.9119 & -- \\
Theory-derived predictor + magnitude\newline
+ scenario + model & 0.9120 & 0.00010 \\
Theory-derived predictor + quantile\newline
+ scenario + model & 0.9182 & -- \\
Theory-derived predictor + magnitude\newline
+ quantile + scenario\newline
+ model & 0.9185 & 0.00032 \\
\bottomrule
\end{tabularx}
\end{table}

\clearpage
\section{Complete joint stopping sweep}
\label{supp:stopping_sweep}

The retrospective stopping evaluation examined 14 quantile-standard-error tolerances and four nested monitored quantile sets. Table~\ref{tab:stopping_sweep} reports the complete grid. Each cell contains the median percentage of trajectories saved across 3,300 stopping experiments (100 stopping experiments for each of 33 model--scenario pairs), followed by the percentage of experiments in which the precision criterion was satisfied within the available trajectory budget. If an experiment never satisfied the criterion, we assigned the full submitted trajectory count and zero savings.

For downstream ensemble comparisons, we evaluated operating points targeting median trajectory savings of 25\%, 50\%, and 75\% across stopping experiments. For each target, the operating point minimized absolute deviation from the target median savings; ties were resolved by higher criterion-met rate, then a higher maximum monitored quantile, then a lower tolerance. We report results for the operating point targeting 75\% median savings, which yielded a tolerance of 7,500 hospitalizations and monitored quantiles through $q=0.95$. Ensemble reconstructions used the stopped trajectory prefixes from each stopping experiment.

% \begin{landscape}
\begin{table}[H]
\centering
\caption{Complete joint stopping sweep. Entries are median trajectory savings (\%) / criterion-met rate (\%).}
\label{tab:stopping_sweep}
\addcontentsline{toc}{subsection}{Table \thetable: Complete joint stopping sweep}
\begin{tabular}{rcccc}
\toprule
Tolerance & $q\leq0.90$ & $q\leq0.95$ & $q\leq0.975$ & $q\leq0.99$ \\
\midrule
1,000 & 0.0 / 3.1 & 0.0 / 3.0 & 0.0 / 2.7 & 0.0 / 0.4 \\
1,500 & 0.0 / 10.1 & 0.0 / 8.1 & 0.0 / 5.5 & 0.0 / 3.5 \\
2,000 & 0.0 / 20.5 & 0.0 / 13.6 & 0.0 / 7.1 & 0.0 / 5.7 \\
2,500 & 0.0 / 33.9 & 0.0 / 26.4 & 0.0 / 14.6 & 0.0 / 9.8 \\
3,000 & 0.0 / 43.6 & 0.0 / 37.4 & 0.0 / 25.5 & 0.0 / 14.3 \\
4,000 & 30.6 / 60.7 & 0.0 / 51.8 & 0.0 / 42.7 & 0.0 / 26.0 \\
5,000 & 58.3 / 66.5 & 41.7 / 62.5 & 10.0 / 53.6 & 0.0 / 37.4 \\
6,000 & 66.7 / 69.4 & 58.3 / 67.1 & 44.4 / 62.3 & 0.0 / 49.2 \\
7,500 & 80.0 / 76.8 & 72.2 / 74.2 & 66.7 / 72.0 & 50.0 / 67.1 \\
10,000 & 83.3 / 89.7 & 83.3 / 84.8 & 83.3 / 83.2 & 83.3 / 81.2 \\
12,500 & 86.1 / 93.7 & 86.1 / 90.4 & 83.3 / 88.0 & 83.3 / 86.4 \\
15,000 & 90.0 / 95.2 & 90.0 / 93.9 & 86.1 / 92.6 & 86.1 / 91.2 \\
20,000 & 90.0 / 97.0 & 90.0 / 96.9 & 90.0 / 96.8 & 90.0 / 96.7 \\
30,000 & 90.0 / 97.3 & 90.0 / 97.3 & 90.0 / 97.3 & 90.0 / 97.3 \\
\bottomrule
\end{tabular}
\end{table}
% \end{landscape}

% Original directory: prospective_bootstrap_se_joint_sweep/
\begin{figure}[H]
\centering
\includegraphics[width=\textwidth]{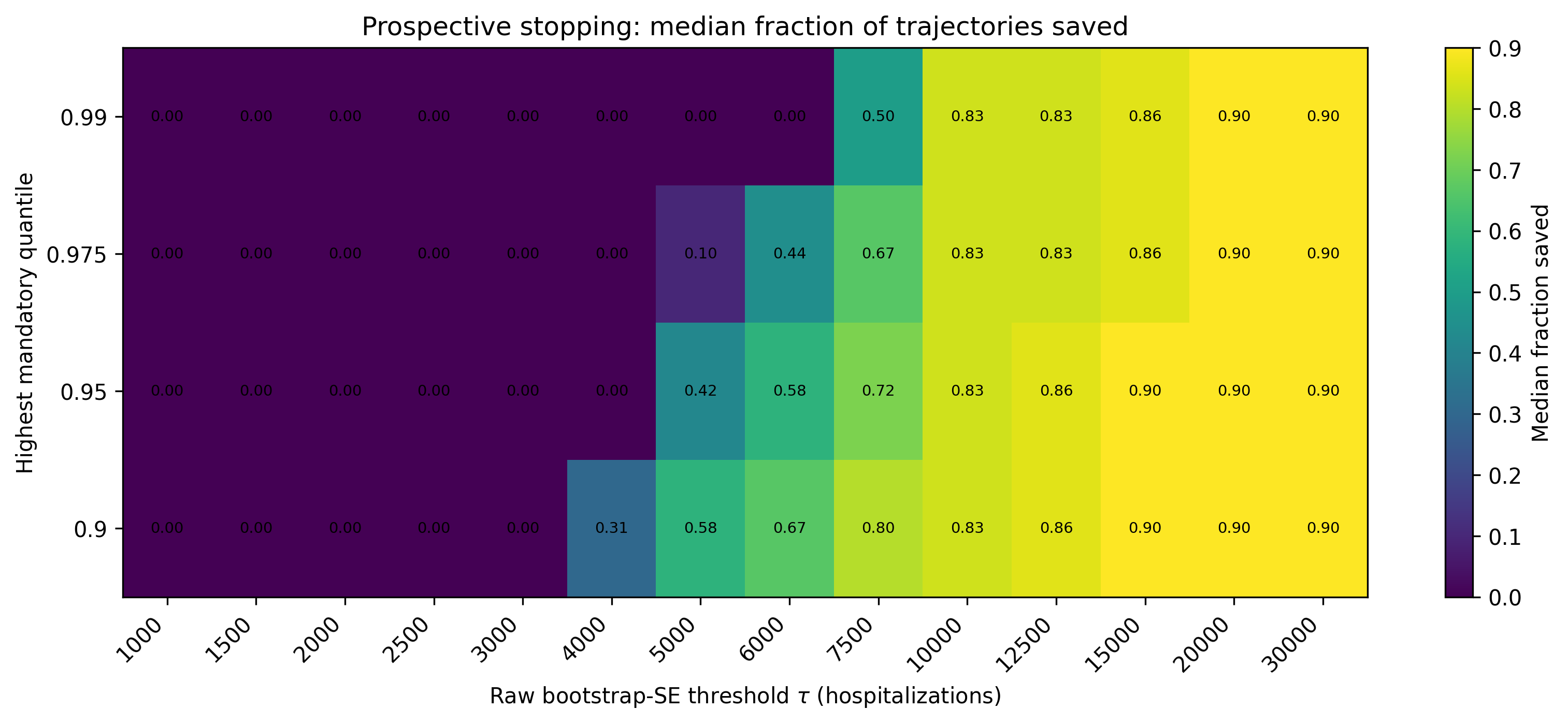}
\caption{Joint adaptive stopping across 14 quantile standard error tolerances and four nested monitored quantile sets, pooling all 33 model--scenario pairs and 100 stopping experiments per pair. Color indicates the median fraction of trajectories saved. }
\label{fig:stopping}
\addcontentsline{toc}{subsection}{Figure \thefigure: Joint adaptive stopping: median trajectory savings}
\end{figure}

\section{Quantile sampling at empirical CDF plateaus}
\label{supp:empirical_gap_asymptotics}

For each of four models (ACCIDDA-FlepiMoP, CEPH-MetaFlu, UT-ImmunoSEIRS, and PSI-M3) under three scenarios, we sampled up to $10^7$ trajectories independently with replacement from the empirical distribution of submitted trajectories, using 1,000 independent replicates per sample size. We estimated quantile standard errors across these replicates for the 23 monitored quantiles and 43 forecast horizons. The evaluated sample sizes were $n\in\{50,\allowbreak 100,\allowbreak 200,\allowbreak 400,\allowbreak 600,\allowbreak 1000,\allowbreak 2000,\allowbreak 5000,\allowbreak 10{,}000,\allowbreak 20{,}000,\allowbreak 50{,}000,\allowbreak 100{,}000,\allowbreak 250{,}000,\allowbreak 500{,}000,\allowbreak 10^6,\allowbreak 2\times10^6,\allowbreak 5\times10^6,\allowbreak 10^7\}$. Each replicate drew multinomial counts over the submitted trajectories with equal cell probabilities and calculated linearly interpolated quantiles from the resulting weighted order statistics. %We selected PSI-M3 from the remaining models by minimizing the maximum theoretical half-gap standard-error limit over the three scenarios, 43 horizons, and 23 monitored quantiles.

Sample quantiles can oscillate between the endpoints of a nonunique population quantile interval \citep{ramachandramurtyCommentsQuantilesOrder1973}. For a discrete reference distribution with adjacent distinct support points $a<b$ and no probability mass in $(a,b)$, consider a quantile level $q$ satisfying $F(a)=q$, where $0<q<1$. At this CDF plateau, the empirical CDF $\widehat F_n(a)$ fluctuates around $q$. By the central limit theorem,
\[
\Pr\{\widehat F_n(a)<q\}\to\frac12.
\]
Consequently, the empirical $q$-quantile approaches either $a$ or $b$, with asymptotic probabilities $1/2$ each. For an interpolated empirical quantile, interpolation across the gap occurs with vanishing probability as the sample size increases. Thus,
\begin{equation}
\widehat Q_n(q)\xrightarrow{d}
\frac12\delta_a+\frac12\delta_b,
\qquad
\lim_{n\to\infty}\operatorname{SD}\{\widehat Q_n(q)\}
=\frac{b-a}{2}.
\label{eq:supp_gap_half_width}
\end{equation}
Here $\delta_x$ denotes a point mass at $x$. In contrast, when $q$ does not coincide with the probability level of a CDF plateau, the empirical quantile converges to a single support point and its standard error tends to zero.

At $n=10^7$, the largest observed quantile standard errors across the monitored quantiles and horizons in Scenario A were 537.2, 7,817.1, 5,787.4, and 455.2 incident hospitalizations for ACCIDDA-FlepiMoP, CEPH-MetaFlu, UT-ImmunoSEIRS, and PSI-M3, respectively. Their corresponding largest theoretical half-gap limits were 537.2, 7,826.5, 5,784.7, and 455.0. Across all scenarios and model--horizon--quantile cells with an exact CDF plateau boundary and predicted limit greater than 50 hospitalizations ($n=1,636$ cells), observed and predicted standard errors at $10^7$ trajectories had a Pearson correlation greater than 0.99 and a mean absolute difference of 0.20 hospitalizations.

\begin{figure}[H]
\centering
\includegraphics[width=\textwidth]{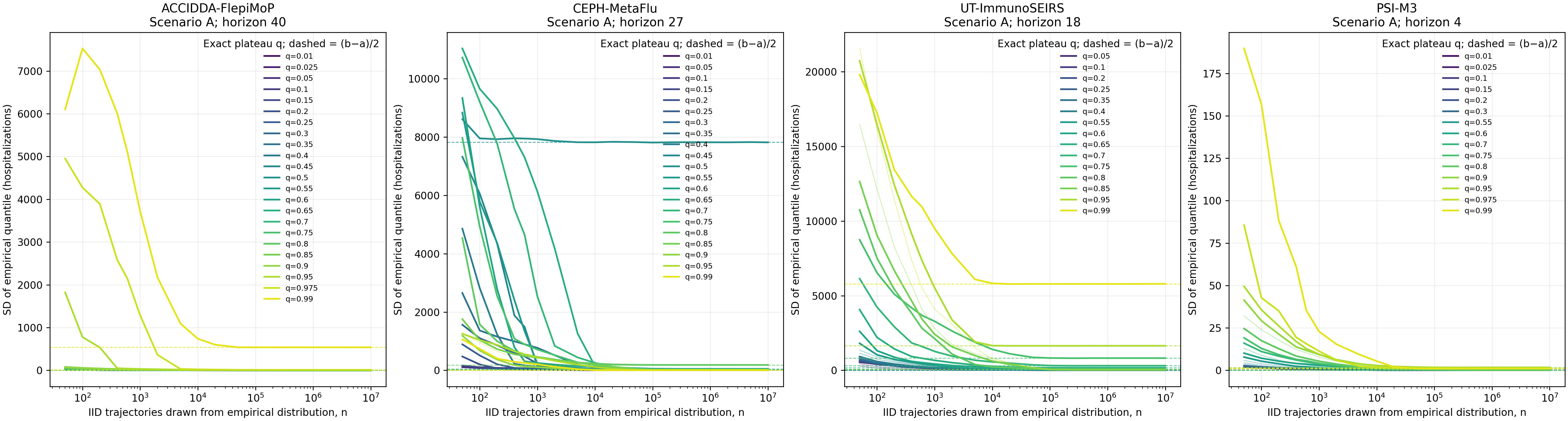}
\caption{Quantile standard error across up to $10^7$ i.i.d. draws from the empirical trajectory distributions for Scenario A. Each curve shows the standard deviation of the empirical quantile across 1,000 independent replicates for one horizon. Dashed lines indicate theoretical limits $(b-a)/2$ where the monitored quantile coincides with an exact empirical CDF plateau. PSI-M3 provides a lower-uncertainty comparison.}
\label{fig:supp_gap_convergence_a}
\addcontentsline{toc}{subsection}{Figure \thefigure: Quantile standard error convergence at empirical CDF gaps}
\end{figure}

% \begin{figure}[H]
% \centering
% \includegraphics[width=\textwidth]{figures/FIG_IID_quantile_SE_convergence_scenario_B.png}
% \caption{Empirical-distribution quantile SE convergence for Scenario B, with the same methods and theoretical half-gap limits as Supplementary Figure~\ref{fig:supp_gap_convergence_a}.}
% \label{fig:supp_gap_convergence_b}
% \end{figure}

% \begin{figure}[H]
% \centering
% \includegraphics[width=\textwidth]{figures/FIG_IID_quantile_SE_convergence_scenario_C.png}
% \caption{Empirical-distribution quantile SE convergence for Scenario C, with the same methods and theoretical half-gap limits as Supplementary Figure~\ref{fig:supp_gap_convergence_a}.}
% \label{fig:supp_gap_convergence_c}
% \end{figure}

\section{Ensemble validation across vaccination scenarios}
\label{supp:ensemble_validation}

Stopped and full ensembles generally agreed, although occasional larger upper-interval deviations occurred for the untrimmed LOP, consistent with its sensitivity to outlying predictions discussed by \citet{howertonContextdependentRepresentationBetweenmodel2023}.

\begin{figure}[H]
\centering
\includegraphics[width=\textwidth]{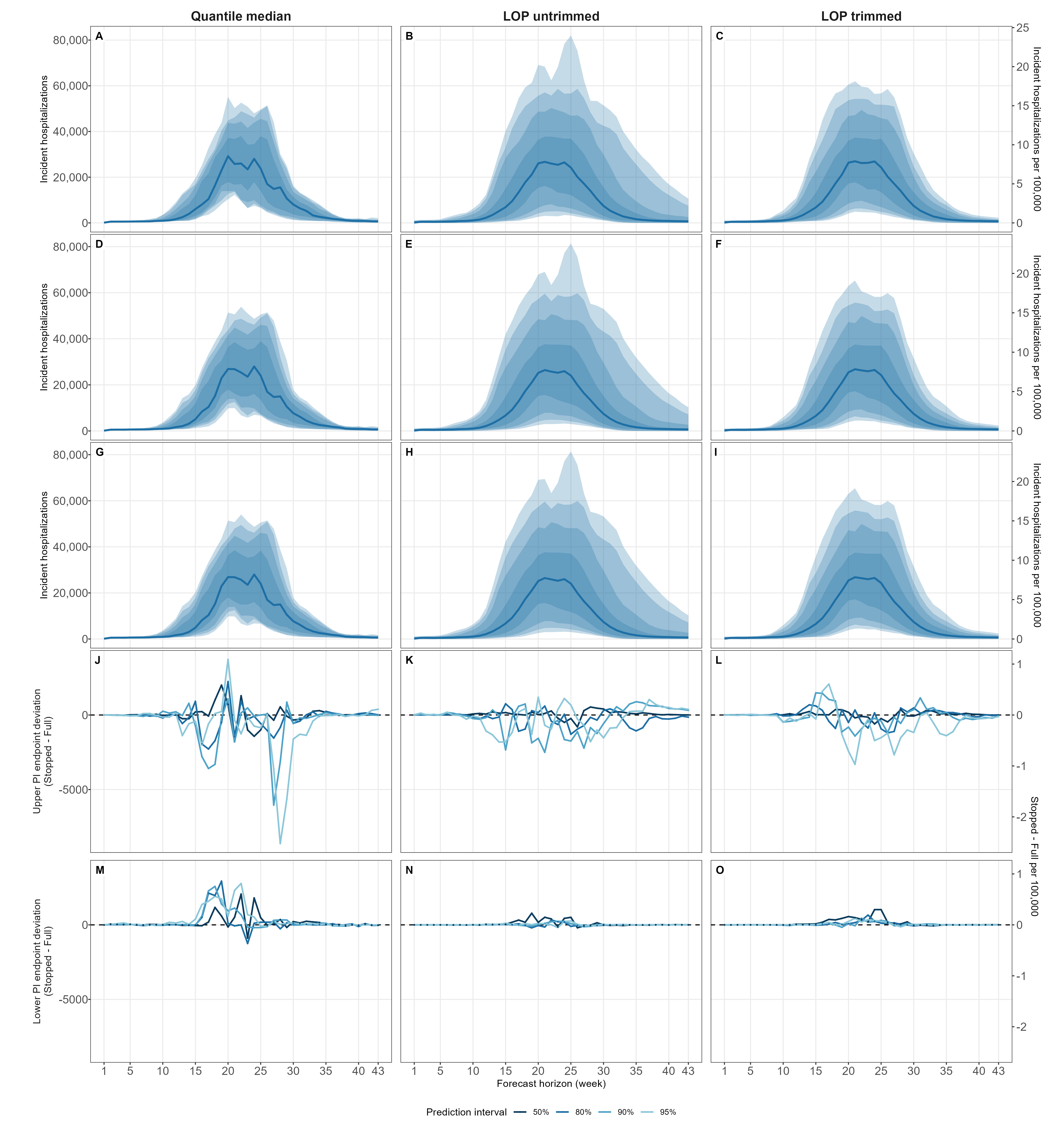}
\caption{Ensemble comparison for one Scenario B stopping experiment (35\% lower vaccination coverage among people younger than 65 years). Figure conventions follow the main-text Scenario A ensemble validation figure.}
\label{fig:validation_B}
\addcontentsline{toc}{subsection}{Figure \thefigure: Ensemble validation under Scenario B}
\end{figure}

\begin{figure}[H]
\centering
\includegraphics[width=\textwidth]{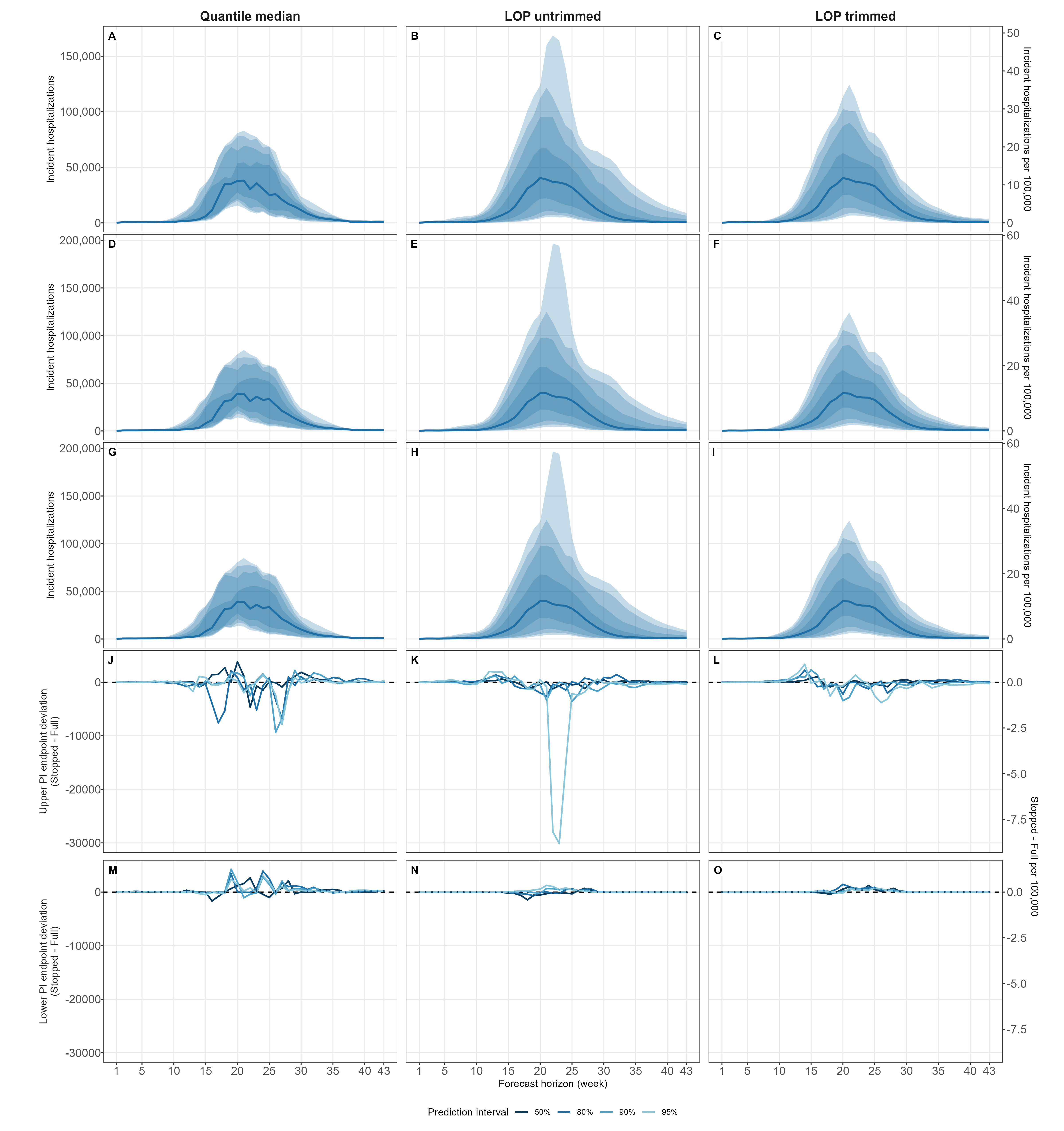}
\caption{Ensemble comparison for one Scenario C stopping experiment (no vaccination). Figure conventions follow the main-text Scenario A ensemble validation figure.}
\label{fig:validation_C}
\addcontentsline{toc}{subsection}{Figure \thefigure: Ensemble validation under Scenario C}
\end{figure}

\section{A priori sample size calculation from the DKW inequality}
\label{supp:dkw_calculation}

For $n$ independent observations from a distribution with CDF $F$, let $\widehat F_n$ denote the empirical CDF. The Dvoretzky--Kiefer--Wolfowitz (DKW) inequality \citep{dvoretzkyAsymptoticMinimaxCharacter1956,massartTightConstantDvoretzkyKieferWolfowitz1990} bounds the probability that the maximum absolute CDF estimation error exceeds a tolerance $\epsilon$:
\begin{equation}
\Pr\left\{\sup_x |\widehat F_n(x)-F(x)|>\epsilon\right\}
\leq 2\exp(-2n\epsilon^2).
\end{equation}

We extended this bound to $J$ outcome distributions estimated from the same $n$ complete trajectories. Let $F_j$ and $\widehat F_{n,j}$ denote the true and empirical CDFs for outcome $j$, respectively. The simultaneous precision requirement is satisfied when every empirical CDF differs from its true CDF by at most $\epsilon$. Failure occurs if at least one CDF exceeds this tolerance.

The union bound states that the probability of at least one failure is no greater than the sum of the individual failure probabilities. Applying it to the $J$ DKW bounds gives
\begin{equation}
\begin{aligned}
&\Pr\left\{\max_{1\leq j\leq J}\sup_x
|\widehat F_{n,j}(x)-F_j(x)|>\epsilon\right\}\\
&\qquad\leq
\sum_{j=1}^{J}
\Pr\left\{\sup_x|\widehat F_{n,j}(x)-F_j(x)|>\epsilon\right\}\\
&\qquad\leq 2J\exp(-2n\epsilon^2).
\end{aligned}
\end{equation}
This bound requires independent complete trajectories, but allows dependence among outcomes or forecast horizons within each trajectory.

To ensure that all $J$ CDF errors are at most $\epsilon$ with probability at least $1-\alpha$, we require $2J\exp(-2n\epsilon^2)\leq\alpha$. Solving for the minimum integer sample size gives
\begin{equation}
n\geq \left\lceil\frac{\ln(2J/\alpha)}{2\epsilon^2}\right\rceil.
\label{eq:supp_dkw_sample_size}
\end{equation}

At $\epsilon=0.05$ and $\alpha=0.05$, this gives 738 trajectories for $J=1$, 1,491 for $J=43$, and 1,710 for $J=129$. The latter two requirements are approximately 2.02 and 2.32 times the single-CDF requirement, respectively.

These guarantees concern the underlying model--output CDFs. In our simulation study, we approximated these CDFs using 150,000 reference trajectories, so the errors measured against the reference CDFs also reflect uncertainty in the reference estimates.

\section{Trajectory simulator and CDF-error evaluation}
\label{supp:trajectory_simulator}

We used a synthetic epidemic-curve simulator rather than a mechanistic transmission model to directly control variation in epidemic timing, magnitude, and shape for this illustrative evaluation of CDF estimation precision.

We generated 43-week hospitalization trajectories from a four-component mixture with regime probabilities 0.83 (ordinary), 0.09 (high magnitude), 0.06 (delayed), and 0.02 (rare early peak). For each trajectory, the weekly rate followed a Gaussian-shaped epidemic curve with a random center, width, amplitude, background rate, and additive noise. The baseline center was normally distributed with mean 20 weeks and standard deviation 2.7 weeks, with regime-specific shifts of 1, 12, and $-10$ weeks. The baseline width was the larger of 2 weeks and a normal draw with mean 6 and standard deviation 1, with a multiplicative factor 0.6 for the rare-early-peak regime. The amplitude followed a lognormal distribution with log-scale mean $\log(0.46)$ and standard deviation 0.22, multiplied by 1.7, 0.85, and 1.3 in the three nonordinary regimes, respectively. The background rate was uniform on $[0.015,0.05]$. Independent Gaussian terms with standard deviations 0.014 (shared across weeks of a trajectory) and 0.009 (week-specific) were added to the weekly curve. Specifically, with $t=0,\ldots,42$, the unscaled rate was
\begin{equation}
P_t = U + A\exp\!\left[-\frac12\left(\frac{t-C}{W}\right)^2\right]+Z+E_t,
\end{equation}
where $U\sim\operatorname{Uniform}(0.015,0.05)$, $Z\sim N(0,0.014^2)$, and $E_t\overset{\mathrm{iid}}{\sim}N(0,0.009^2)$; $A$, $C$, and $W$ follow the regime-specific distributions above. 

We clipped the synthetic epidemic curve $P_t$ to $[0,2]$ and scaled it to a maximum of 160,000 weekly hospitalizations. We then converted hospitalization counts to rates per 100,000 using the U.S. population of 341,784,857:
\begin{equation}
R_t=\frac{100{,}000}{341{,}784{,}857}
\left[80{,}000\min\{2,\max\{0,P_t\}\}\right].
\end{equation}
The resulting weekly hospitalization rates ranged from 0 to approximately 46.81 per 100,000.

We generated 150,000 reference trajectories to approximate the population CDFs. We then generated 35 independent simulation replicates, each containing 10,000 trajectories, and evaluated 18 sample sizes from 50 to 10,000 using prefixes of each replicate. For each sample, we calculated peak magnitude (maximum weekly rate), peak timing (week of maximum rate), and cumulative burden (sum of weekly rates across 43 weeks). We measured maximum absolute CDF error relative to the corresponding reference CDF for each outcome and across all 43 weekly marginal hospitalization distributions. At each sample size, we reported the median and range of these errors across the 35 replicates. The reference CDFs approximate, rather than equal, the population CDFs.

% \section{SMH Resampling and stopping experiment design}
% \label{supp:resampling}

% Our SMH analysis used two resampling procedures:

% \begin{itemize}
%     \item \textbf{Full-submission uncertainty}
%     \begin{itemize}
%         \item \textbf{Resampling:} 20,000 trajectory bootstrap replicates per model--scenario pair.
%         \item \textbf{Evaluation points:} Full submitted $N_{ms}$.
%         \item \textbf{Purpose:} Estimate full-submission quantile standard error.
%     \end{itemize}

%     \item \textbf{Adaptive stopping experiment}
%     \begin{itemize}
%         \item \textbf{Resampling:} 100 stopping experiments per model--scenario pair, with 20,000 bootstrap replicates at each checkpoint within each experiment.
%         \item \textbf{Evaluation points:} $n=50,100,\ldots,N_{ms}$, with the exact final $N_{ms}$ appended when needed.
%         \item \textbf{Purpose:} Estimate quantile standard error as trajectories accumulate and identify the first crossing of the stopping criterion.
%     \end{itemize}
% \end{itemize}

\bibliographystyle{elsarticle-harv}
\bibliography{references}